\documentclass[pdflatex,sn-mathphys-num]{sn-jnl}

\usepackage{lmodern}
\usepackage{float}

\usepackage{graphicx}
\usepackage{geometry}
\usepackage{cancel}
\usepackage{multirow}

\usepackage{amsmath,amssymb,amsfonts}
\usepackage{amsthm}
\usepackage{float}
\usepackage{stmaryrd}
\usepackage{mathrsfs}
\usepackage{mathtools,xparse}
\DeclarePairedDelimiter{\abs}{\lvert}{\rvert}

\usepackage[dvipsnames,svgnames]{xcolor}
\usepackage{textcomp}
\usepackage{bm}
\usepackage{upgreek}

\usepackage[title]{appendix}
\usepackage{manyfoot}
\usepackage{tabularx}
\usepackage{booktabs}

\usepackage{algorithm}
\usepackage{algorithmicx}
\usepackage{algpseudocode}
\usepackage{listings}

\usepackage{pdfcomment}
\usepackage{soul}
\usepackage{fontawesome5}

\usepackage[abs]{overpic}
\usepackage{nicefrac}

\newcommand{\gammadown}{\raisebox{-0.4ex}{$\scriptstyle\Gamma$}}

\newlength{\bigfboxsep}
\newcommand{\norm}[1]{{\|#1\|}}

\newcommand{\tr}{\operatorname{tr}}

\begin{document}

\title[Article Title]{Quantifying the role of tissue compliance in intrathecal drug transport using fluid-structure interaction simulations}

\author[1]{\fnm{Deshik Reddy} \sur{Putluru}}
\email{dputluru@purdue.edu}

\author[1]{\fnm{Zhuogen} \sur{Li}}
\email{li4449@purdue.edu}

\author*[1,2]{\fnm{Hector} \sur{Gomez}} \email{hectorgomez@purdue.edu}

\affil*[1]{\orgdiv{School of Mechanical Engineering}, \orgname{Purdue University}, \orgaddress{\street{585 Purdue Mall}, \city{West Lafayette}, \postcode{47907}, \state{Indiana}, \country{USA}}}

\affil[2]{\orgdiv{Weldon School of Biomedical Engineering}, \orgname{Purdue University}, \orgaddress{\street{206 S Martin Jischke Dr}, \city{West Lafayette}, \postcode{47907}, \state{Indiana}, \country{USA}}}

\abstract{
Intrathecal drug delivery is widely used to treat central nervous system disorders by administering therapeutics directly into the cerebrospinal fluid (CSF). 
However, direct administration does not guarantee sufficient exposure at the target site. 
Drug redistribution depends on CSF dynamics, spinal anatomy, injection conditions, and the compliance of the tissues surrounding the subarachnoid space. 
Computational models allow us to investigate the contributions of different physical mechanisms to intrathecal drug transport. 
However, most existing models either assume rigid walls or prescribe wall motion from imaging data, rather than predicting tissue deformation through coupled CSF-tissue interactions.
Here, we model intrathecal drug transport using fluid-structure interaction (FSI) simulations of a full-length, subject-specific human spinal canal with anatomically resolved nerve roots and a closed caudal end. 
To evaluate the effects of compliance, we compare the drug transport predictions from FSI simulations with those from rigid-wall simulations. 
During injection, the absence of a volume-accommodation mechanism in rigid-wall simulations causes significant bulk CSF motion and drug transport.
After injection, tissue compliance affects drug transport predictions with effects that depend on the injection location and tissue stiffness. 
These results demonstrate that accounting for tissue compliance is essential for realistic predictions of intrathecal drug distribution.
}


\maketitle
\section{Introduction}
Central nervous system (CNS) disorders are the leading cause of global disease burden~\cite{steinmetz2024global}. 
A central challenge in treating these disorders is drug delivery. 
Conventional routes of administration rely on systemic circulation, where the blood--brain barrier (BBB) restricts drug entry into the CNS~\cite{pardridge2005blood}. 
%
Intrathecal drug delivery (ITDD) bypasses the BBB by injecting drugs directly into the subarachnoid space with cerebrospinal fluid (CSF) as the carrying medium~\cite{de2022intrathecal,papisov2013physiology}.

Although ITDD is widely used in clinical practice, drug delivery is difficult to predict. 
A weaker clinical outcome can arise from inadequate exposure at target or limited biological efficacy despite sufficient exposure. 
Understanding intrathecal transport is critical for estimating drug exposure, interpreting therapeutic response, and guiding the design of injection strategies.

Experimental imaging techniques such as magnetic resonance imaging (MRI) and radiotracer imaging measure CSF flow and intrathecal solute redistribution in vivo~\cite{eide2018magnetic,dyke2020mri,verma2020intrathecal}. 
However, they are limited by spatial and temporal resolution. Observation duration is constrained by scan time, while repeated imaging is restricted by participant burden and contrast or radiotracer exposure.
Additionally, MRI signal intensity does not directly provide tracer concentration without appropriate calibration, limiting the quantitative interpretation of regional enhancement and retention patterns.
Computational models complement experiments by predicting high-resolution CSF flow and solute transport under different physiological conditions and injection protocols.

Previous studies have investigated how injection protocols~\cite{burla2024evaluating,seiner2022investigation,haga2017numerical} and CSF pulsatility, described by oscillation frequency and stroke volume~\cite{hsu_frequency_2012}, affect intrathecal drug redistribution. 
Researchers also used computational methods to examine how microanatomical structures~\cite{stockman2006effect,stockman2007effect,haga2017numerical,tangen_cns_2015,wang2024numerical,parras2025reduced}, spinal curvature~\cite{coenen_subject-specific_2019}, and eccentricity made by cord with dura mater~\cite{sanchez_bulk_2018,gutierrez2021modelling} affect CSF flow and drug transport.
Asymptotic analyses~\cite{sanchez_bulk_2018,lawrence2019dispersion} have shown that nonlinear convective acceleration contributes to bulk CSF motion, with characteristic velocities comparable to those inferred from radionuclide measurements~\cite{greitz1996proposed,di1964movement}. For comprehensive reviews, see Refs.~\cite{linninger_cerebrospinal_2016,kurtcuoglu2019modelling}.

Computational models of spinal CSF flow have largely assumed spinal walls to be rigid, ignoring tissue compliance~\cite{seiner2022investigation,burla2024evaluating}. 
In rigid-wall models, the CSF domain is stationary. Hence, the flow imposed at the cranial boundary and the volume added during injection must be balanced through an artificial outlet to satisfy mass conservation.
In vivo, the spinal subarachnoid space (SAS) is closed at the caudal end, and the oscillatory CSF flow is accommodated by deformation of the spinal tissues.
Approximating the SAS as rigid with an open caudal end would alter the CSF flow and drug transport mechanisms and can lead to inaccurate predictions of drug transport.

Recent studies have modeled drug transport using full spine geometries with closed caudal end by prescribing motion of the subarachnoid-space boundaries. 
Ref.~\cite{kuttler2010understanding} used a moving-grid approach to model respiratory-driven dura compression and computed cycle-averaged flow fields to advect the drug for long-time drug transport. 
Refs.~\cite{tangen_cns_2015,tangen_computational_2017} prescribed boundary motion inferred from the phase lag and attenuation of MRI-derived CSF velocity waveforms. 
Ref.~\cite{khani20253d} modeled drug transport in a non-human primate spinal geometry by prescribing mesh motion based on MRI-derived volumetric flow rates measured at a few vertebral levels.
The study uses the flow-rate imbalances between adjacent axial sections to determine the temporal variation of cross-sectional area of subarachnoid space. 
This approach preserves closed-domain volume balance, but it requires interpolation between MRI acquisition planes and assumes radially uniform deformation at each cross section.
Because the boundary motion is prescribed, these models do not determine how tissue stiffness and deformation mechanics alter the CSF flow and the drug distribution.
Our recent study~\cite{putluru2025mixed} instead predicts CSF flow and tissue deformation in a spinal canal with a closed caudal end, driven by CSF inflow prescribed at the foramen magnum using a mixed-dimensional fluid-structure interaction model.
However this study did not simulate intrathecal drug transport and also omitted nerve roots, which can significantly alter CSF flow and drug transport~\cite{tangen_cns_2015,parras2025reduced}.

Existing computational models of drug transport either use rigid-walls with open caudal end to accommodate volume changes or prescribe wall motion from measured flow data that is often sparse.
Predictive models of tissue compliance, in contrast, have focused on CSF flow but not drug transport. 
The role of tissue compliance in intrathecal drug transport therefore remains unresolved. 
Whether tissue compliance only perturbs the flow field or changes regional drug exposure in an anatomically detailed human spinal canal remains unknown.

In this study, we model intrathecal drug transport using a mechanistic and predictive computational framework that accounts for tissue compliance by modeling fluid-structure interaction (FSI). 
We consider a full-length, subject-specific, anatomically realistic spinal canal geometry, where tissue compliance allows us to retain a closed caudal end. 
The FSI model computes the coupled CSF flow and tissue deformation. 
We drive the CSF flow with a pulsatile velocity boundary condition at the foramen magnum obtained from MRI measurements. 
We passively couple a scalar transport model to the FSI model, using the computed CSF velocity to drive drug advection on the moving SAS domain.
To quantify the effects of compliance, we compare the predicted drug concentrations with those from rigid-wall simulations, which accommodate the injected volume through an open caudal boundary. 
We perform simulations at different injection locations and examine the influence of tissue stiffness by varying the effective Young’s modulus. 
Our results show that accounting for compliance significantly alters drug transport predictions, with effects that vary with drug location and tissue stiffness.
Our simulations indicate that tissue compliance is essential for predicting the drug spread patterns observed in vivo.

\section{Biophysical model}
\begin{figure}[!tbp]
    \centering
    \includegraphics[width=\linewidth]{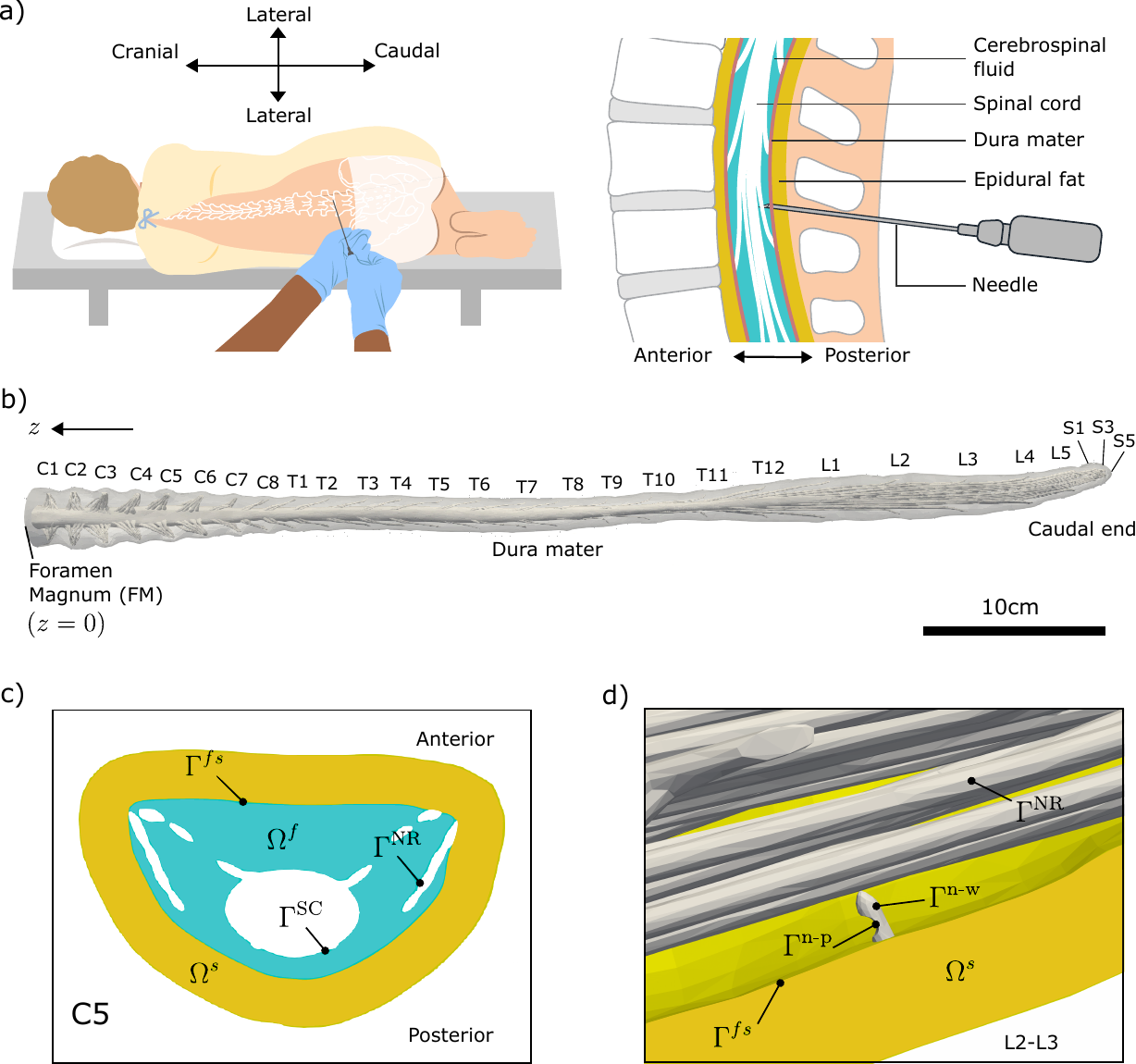}
    \caption{a) (Left) Illustration of intrathecal injection through lumbar puncture. (Right) Schematic of spinal canal in sagittal view. Adapted from \href{https://commons.wikimedia.org/wiki/File:Diagram_showing_how_you_have_a_lumbar_puncture_CRUK_157.svg}{Cancer Research UK} (\href{https://creativecommons.org/licenses/by-sa/4.0/}{CC BY-SA 4.0}). b) Geometrical model used in the current study. The geometry, obtained from \cite{sass_3d_2017}, extends from the foramen magnum (FM) to the closed caudal end and includes the spinal cord nerve roots. We align the geometry such that $+z$-axis points in the caudocranial direction with $z$=0 at foramen magnum. c) Cross-sectional view of the spine at the C5 level illustrating the different subdomains. The SAS filled with CSF (cyan) is denoted by $\Omega^f$, the surrounding tissue (yellow) by $\Omega^s$. The interface between the CSF and the tissue is denoted by $\Gamma^{fs}$. The thickness of the tissue is spatially uniform and equals 4 mm. d) Zoomed inset at injection site showing a 22G Whitacre needle between L2-L3 levels with its port facing cranially. The needle port and wall are denoted by $\Gamma^{\mathrm{n\text{-}p}}$ and $\Gamma^{\mathrm{n\text{-}w}}$, respectively. Both the needle wall and nerve root boundaries are colored light gray and are not part of the computational domain.
    }
    \label{fig:biophysical_model}
\end{figure}

Fig.~\ref{fig:biophysical_model}a shows a schematic of intrathecal injection in a human subject in the lateral position. The inset shows a sagittal view of the spinal canal anatomy. We model the CSF flow in the SAS (cyan), and the surrounding tissues: dura mater (brown) and epidural fat (yellow). We treat the spinal cord and nerve roots as rigid because their material properties and geometry make them much less deformable than the dura mater and epidural fat. To isolate the effects of compliance, we simulate drug transport during the first few hours after injection and neglect drug degradation, binding, tissue uptake, and secondary clearance pathways.

We represent the dura mater and epidural fat as a single effective layer that captures the net compliance of tissues surrounding the SAS. 
Epidural fat is unevenly distributed and discontinuous along the spinal canal~\cite{de2011epidural}, but its geometry is poorly characterized. 
Here, we assume a uniform thickness of 4 mm for the effective layer throughout the spinal canal.

We obtain subject-specific surface meshes of the spinal cord, dura mater, and nerve roots from \cite{sass_3d_2017}. 
These geometries, together define a full-length spinal SAS, extending from the foramen magnum to the caudal end. 
In Fig.~\ref{fig:biophysical_model}b, we label the spine according to its vertebral levels, from C1 to S5, where C, T, L, S represent the cervical, thoracic, lumbar, and sacral regions respectively. We align the $z$-axis with the caudocranial direction, with $z=0$ at the foramen magnum and $z$ positive cranially (Fig.~\ref{fig:biophysical_model}b).
We construct the geometry of the epidural tissue by uniformly extruding the dura mater surface outward by 4 mm along its surface normal. Fig.~\ref{fig:biophysical_model}c illustrates a cross-section slice of the resulting computational domain and geometry. We model the injection using a 22G Whitacre needle with its port facing cranially (Fig.~\ref{fig:biophysical_model}d).

\subsection{Computational domains and boundaries}
The computational domain, $\Omega$, consists of two time-evolving subdomains, $\Omega^f$ and $\Omega^s$, such that $\Omega=\Omega^f\cup\Omega^s$. The fluid domain, $\Omega^f$, represents the CSF-filled SAS, the solid domain, $\Omega^s$, represents the surrounding effective tissue layer.
We construct the fluid and solid domains to be conformal at the fluid-solid interface $\Gamma^{fs}$, as illustrated in Fig.~\ref{fig:biophysical_model}c.
We exclude the spinal cord, nerve roots, and needle from the computational domain because we treat them as rigid. We denote the spinal-cord, nerve-root, needle-port, and needle-wall boundaries by $\Gamma^{\mathrm{SC}}$, $\Gamma^{\mathrm{NR}}$, $\Gamma^{\mathrm{n\text{-}p}}$, and $\Gamma^{\mathrm{n\text{-}w}}$, respectively (Fig.~\ref{fig:biophysical_model}d).

\subsection{CSF flow and tissue compliance in the spinal canal} \label{sec:Methods}
We model the CSF flow in the spinal subarachnoid space using the incompressible Navier--Stokes equations. The strong form of the governing equations in the Eulerian description reads 
\begin{alignat}{2}
    \rho^f \frac{\partial \bm{v}^f}{\partial t} &+ \rho^f(\bm{v}^f \cdot \nabla)\bm{v}^f = \nabla \cdot \bm{\sigma}^f + \bm{b}^f \label{eq:momentum} &\qquad&\text{in } \Omega^f \times [0,T], \\
    \nabla \cdot \bm{v}^f &= 0 &\qquad&\text{in } \Omega^f \times [0,T], \label{eq:continuity}
\end{alignat}
where $\bm{\sigma}^f=-p^f\bm{I}+\mu^f(\nabla \bm{v}^f + \nabla^T \bm{v}^f)$ is the Cauchy stress tensor, and $\bm{v}^f(\bm{x},t)$ and $p^f(\bm{x},t)$ denote the CSF velocity and pressure, respectively. The constants
$\rho^f$ and $\mu^f$ denote the CSF density and dynamic viscosity, respectively. $\bm{I}$ is the identity tensor, $\nabla^T$ denotes the transpose of $\nabla$, and $\bm{b}^f$ is the body force.

We model the effective surrounding tissue representing the epidural fat and dura mater as a nonlinear hyperelastic solid under finite-deformation kinematics. 
The governing equation for elastodynamics of the combined tissue in the Lagrangian description is
\begin{equation}
    \rho_0 \frac{\partial^2 \bm u}{ \partial t^2} \bigg|_{\bm{X}} = \nabla_{\bm{X}} \cdot (\bm{F}\bm{S}) + \bm{b}^s_0, \qquad \text{in } \Omega^s_0 \times [0,T],
    \label{eq:elastodynamics}
\end{equation}
where $\rho_0$ is the density of the effective surrounding tissue in reference configuration, $\bm{u}(\bm X, t)$ is the displacement field, $\bm{X}$ denotes a material particle, $\bm{F}=\nabla_{\bm{X}}\bm{u} + \bm{I}$ is the deformation gradient, $\bm{b}^s_0$ is the body force in reference configuration. The domain $\Omega^s_0$ represents the reference configuration of $\Omega^s$. We treat the surrounding tissue as a volumetric compressible Neo-Hookean material. We adopt the second Piola-Kirchhoff stress tensor from \cite{putluru2025mixed, simo2006computational}, i.e.,
\begin{equation}
    \bm{S} = 2\frac{\partial \psi^s}{\partial \bm{C}} = \mu^s J^{-2/3} \left( \bm{I} - \frac{1}{3} \bm{C}^{-1} \text{tr}(\bm{C})\right) + \frac{1}{2} \kappa^s \left( J^2 - 1 \right) \bm{C}^{-1},
    \label{h:fat2}
\end{equation}
where $\bm{C}=\bm{F}^T\bm{F}$ is the right Cauchy-Green deformation tensor and $J=\mathrm{det}(\bm{F})$, $\mathrm{tr}(\cdot)$ denotes the trace operator. 
Here $\mu^s$ and $\kappa^s$ are the shear and bulk moduli, obtained from the effective Young's modulus $E$ and Poisson's ratio $\nu^s$ as $\mu^s=\frac{E}{2(1+\nu^s)}$ and $\kappa^s=\frac{E}{3(1-2\nu^s)}$. We calibrate $E$ to match the pulse-wave speed observed in vivo under non-injection conditions (see Appendix~\ref{app:ale-fsi_param}).

\subsection{Intrathecal drug transport}
We assume the drug is neutrally buoyant in CSF and model the drug as a passive scalar with normalized concentration $c$. 
In the Eulerian description, $c$ satisfies the advection--diffusion equation
\begin{equation}
    \label{eq:drug_strong}
    \frac{\partial c} {\partial t} + \nabla \cdot (c\bm{v}^f-D\nabla c) = 0 \qquad \text{in } \Omega^f \times [0,T],
\end{equation}
where $D$ is the molecular diffusivity of the drug in CSF.

\section{Results}

\subsection{Boundary conditions and model parameters}
\begin{figure}
    \centering
    \includegraphics[width=\linewidth]{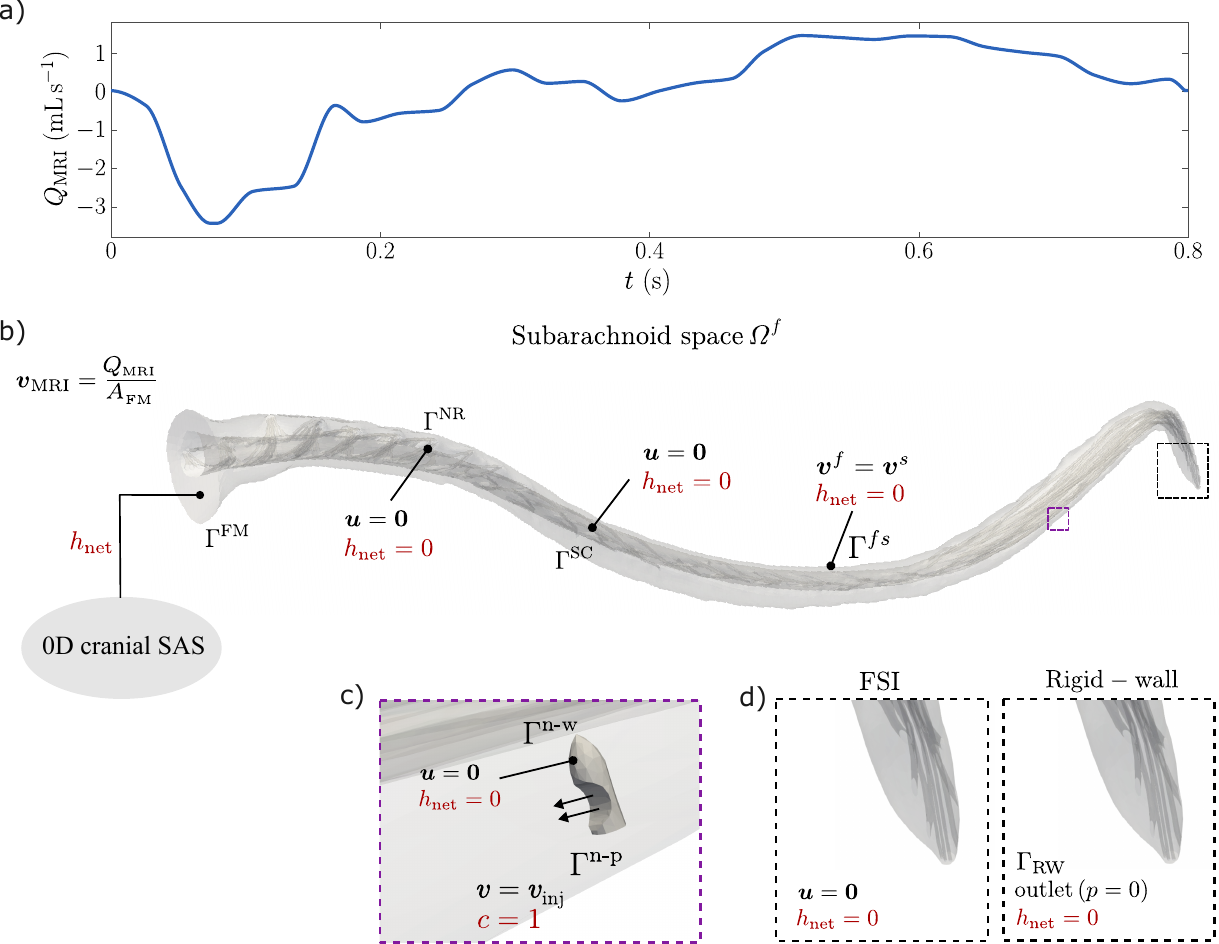}
    \caption{a) CSF flow rate waveform obtained from~\cite{sass_3d_2017}.
    b) We prescribe the velocity $v_{\mathrm{MRI}}$ at
    $\Gamma^{\mathrm{FM}}$. We impose no slip and zero net drug flux on
    $\Gamma^{\mathrm{SC}}$ and $\Gamma^{\mathrm{NR}}$, and enforce velocity
    continuity and zero net drug flux at $\Gamma^{\mathrm{fs}}$. At
    $\Gamma^{\mathrm{FM}}$, we couple the drug flux to a 0D model of the
    cranial SAS. 
    c) During injection, we impose velocity Dirichlet boundary condition, $\bm{v}^f = \bm{v}_{\mathrm{inj}}$ and concentration Dirichlet boundary condition, $c=1$ on  $\Gamma^{\mathrm{n\text{-}p}}$.
    d) Comparison of the caudal boundary conditions used in the FSI and rigid-wall simulations. In the rigid-wall simulation, we open the caudal end to an outlet $\Gamma_{\mathrm{RW}}$ and impose a stabilized zero-pressure outflow condition. 
    }
    \label{fig:boundary_conditions}
\end{figure}

We apply a time-dependent velocity Dirichlet boundary condition at the foramen
magnum, $\bm{v}^f=(0,0,Q_{\mathrm{MRI}}/A_{\mathrm{FM}})$, 

where $Q_{\mathrm{MRI}}$
is the CSF flow-rate waveform measured at C2-C3, the nearest available
measurement location to the foramen magnum~\cite{sass_3d_2017}, and
$A_{\mathrm{FM}}$ is the cross-sectional area of the foramen magnum boundary
$\Gamma^{\mathrm{FM}}$ (Fig.~\ref{fig:boundary_conditions}a).
The flow-rate waveform is asymmetric between the systolic and diastolic phases, with a stroke volume of $0.38~\mathrm{mL}$ and a period of $T_c=0.8~\mathrm{s}$.

We impose no-slip and no-penetration boundary conditions on the spinal cord and nerve root walls.
We prescribe zero displacement at the cranial and caudal ends of the effective tissue layer to represent craniovertebral and coccygeal anchoring of the dura, respectively; see Fig.~\ref{fig:boundary_conditions}b.
The mechanical support provided by tissues exterior to the modeled effective layer is poorly characterized and is not explicitly resolved.
Here, we neglect this external mechanical support and impose a traction-free boundary condition, $\boldsymbol{\sigma}^{s}\boldsymbol{n}^{s} = \boldsymbol{0}$,
on the outer surface of $\Omega^s$, where $\boldsymbol{\sigma}^{s}$ is the Cauchy stress tensor of the solid.
In our previous work~\cite{putluru2025mixed}, we modeled the external mechanical support using a Robin boundary condition and found that the CSF flow predictions agree the best with in vivo measurements when the additional support term was omitted.

Because we neglect drug transport across, and binding to, the dura mater, spinal cord, and nerve root boundaries, we impose a zero net flux boundary condition on $\Gamma^{\mathrm{fs}}$, $\Gamma^{\mathrm{SC}}$, and $\Gamma^{\mathrm{NR}}$ (Fig.~\ref{fig:boundary_conditions}b). 
We denote the net flux as $h_{\text{net}}=D\nabla c \cdot \bm{n}-c\left(\bm{v}^f-\partial_t \bm{u}\right)\cdot\bm{n}$, where $\bm n$ is the unit outward normal to $\Omega^f$.

At the foramen magnum, $\Gamma^{\mathrm{FM}}$, the drug can leave and re-enter the fluid domain, $\Omega^f$.
To account for drug transported into the cranial subarachnoid space (cSAS), we couple the fluid domain to a 0D compartment representing the cSAS.
The compartment is assumed to be well mixed, with volume $V_{\mathrm{cSAS}}$ and spatially uniform drug concentration $c_{\mathrm{cSAS}}(t)$. Because the flow across $\Gamma^{\mathrm{FM}}$ is oscillatory, prescribing a free advective influx when $\bm{v}\cdot\bm{n}<0$ leads to numerical instability~\cite{lynch2020numerical}.
Hence, we prescribe a net flux
\begin{equation}
    h_{\text{net}} =
    \begin{cases}
        -c\,\bm v \cdot \bm n, & \text{if } \bm v \cdot \bm n > 0, \\[6pt]
        -c_{\text{cSAS}}\,\bm v \cdot \bm n, & \text{if } \bm v \cdot \bm n < 0,
    \end{cases}
\end{equation}
where $c_\text{cSAS}$ evolves according to the conservation of drug mass in the 0D compartment model,
\begin{equation}
    \frac{d c_\text{cSAS}}{d t}
    =
    -\frac{1}{V_{\mathrm{cSAS}}}
    \int_{\Gamma_{\mathrm{FM}}}
    h_{\mathrm{net}} \,\mathrm{d}A.
\end{equation}

During the injection window, $0\leq t\leq1~\mathrm{min}$, we prescribe the injection velocity, $\bm{v}^f=\bm{v}_{\mathrm{inj}}$, and concentration, $c=1$, on the needle port $\Gamma^{\mathrm{n\text{-}p}}$ (Fig.~\ref{fig:boundary_conditions}c). We impose no-slip and no-penetration conditions, $\bm{v}^f=\bm{0}$, and zero net drug flux,
$h_{\mathrm{net}}=0$, on the needle wall $\Gamma^{\mathrm{n\text{-}w}}$.

Table~\ref{tab:material_properties_subheading} lists the material and injection parameters used in our simulations.

\begin{table}[!tbp]
    \centering
    \small
    \renewcommand{\arraystretch}{1.2} 
    \begin{tabularx}{\textwidth}{>{\hsize=1.8\hsize}X >{\hsize=0.6\hsize}X >{\hsize=0.6\hsize}X >{\hsize=0.6\hsize}X >{\hsize=0.6\hsize}X}
        \toprule
        \textbf{Parameter} & \textbf{Symbol} & \textbf{Value} & \textbf{Unit} & \textbf{Reference} \\
        \midrule
        \multicolumn{5}{l}{\textbf{Cerebrospinal fluid (CSF)}} \\
        Density & $\rho^f$ & 1000 & kg/m$^3$ & \cite{lui1998densities} \\
        Viscosity & $\mu^f$ & $10^{-3}$ & Pa$\cdot$s & \cite{bloomfield1998effects} \\
        Volume (only cranial) & $V_{\mathrm{cSAS}}$ & $180$ & $\mathrm{mL}$ & \cite{chazen2017automated} \\
        \midrule
        \multicolumn{5}{l}{\textbf{Combined tissue}} \\
        Young's modulus (baseline) & $E$ & 100 & kPa & \cite{putluru2025mixed}, Appendix~\ref{app:ale-fsi_param} \\
        Poisson's Ratio & $\nu^s$ & 0.4 & - & - \\
        Density & $\rho_0$ & 1000 & kg/m$^3$ & - \\
        Thickness & $-$ & 4 & mm & - \\
        \midrule
        \multicolumn{5}{l}{\textbf{Drug injection}} \\
        Diffusivity & $D$ & 2$\times$10$^{-11}$ & m$^2$/s & \cite{ayansiji2023determination} \\
        Injection rate & $Q_{\text{inj}}$ & 5 & mL/min & \cite{verma2020intrathecal} \\
        Injection volume & $V_{\text{inj}}$ & 5 & mL & \cite{verma2020intrathecal,spinraza_prescribing_information_2026} \\
        \bottomrule
    \end{tabularx}
    \caption{Material and injection parameters used in our simulations. We calibrate $E$ against the in vivo pulse-wave speed~\cite{sass_3d_2017} and use $E=100~\mathrm{kPa}$ as the baseline (see Appendix~\ref{app:ale-fsi_param} for the calibration study).}
    \label{tab:material_properties_subheading}
\end{table}

\subsection{Rigid-wall simulations}
To evaluate the effects of compliance, we compare drug transport predicted when using flow fields from simulations with compliance (FSI) and without compliance.
The simulation without compliance uses a rigid-wall model, in which the surrounding tissue is excluded and the SAS boundary is assumed rigid.
Because CSF is incompressible, the caudal end of the spinal domain is opened to accommodate the oscillatory flow imposed at the foramen magnum and satisfy mass conservation; see Fig.~\ref{fig:boundary_conditions}d.
At the outlet $\Gamma_{\mathrm{RW}}$, we impose a backflow-stabilized traction-free boundary condition for the fluid problem~\cite{esmaily2011comparison}.
For the advection-diffusion problem, we prescribe net flux, $h_{\mathrm{net}}=0$, which prevents the drug from artificially exiting the SAS through caudal end.

\subsection{Tissue compliance affects drug transport after lumbar injection}

We distinguish two phases of drug transport: injection and post-injection.
During injection, $0 \leq t \leq 1~\mathrm{min}$, the injection flow and oscillatory CSF flow together advect the drug. Post-injection, $t>1~\mathrm{min}$, only the oscillatory CSF flow advects the drug.

\begin{figure}
    \centering
    \includegraphics[width=\linewidth]{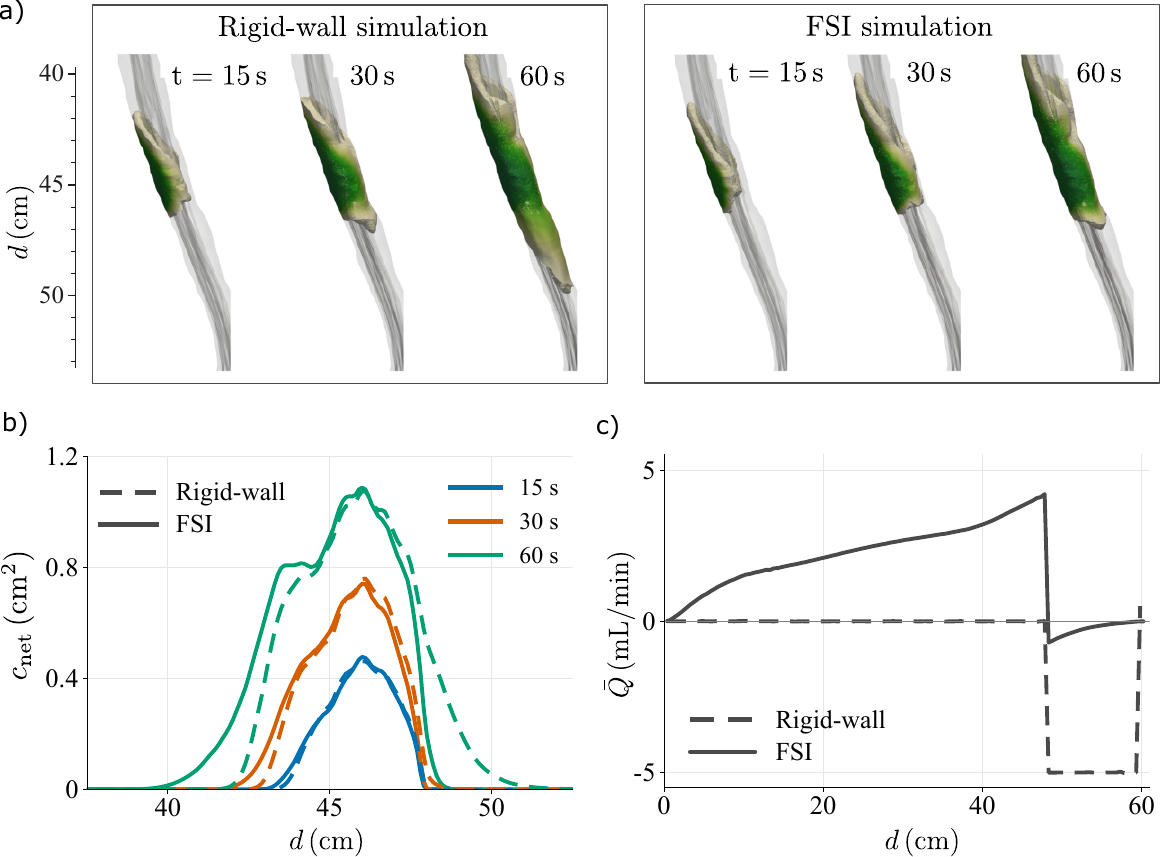}
    \caption{(a) Drug concentration isovolumes during the injection phase for the rigid-wall and FSI simulations.
    The cranial and caudal extrema of $c=0.01$ isosurface defines the corresponding drug fronts.
    At $t=60~\mathrm{s}$, the cranial and caudal fronts are located at $d=41.73$ and $51.84~\mathrm{cm}$ in the rigid-wall simulation, and at $d=39.24$ and $48.72~\mathrm{cm}$ in the FSI simulation.
    (b) Evolution of $c_{\mathrm{net}}(d)$ profiles, at $t=15$, 30, and 60~s.
    Solid and dashed curves represent predictions by FSI and rigid-wall simulations respectively.     
    (c) Cycle-averaged flow rate through $z=-d$, $\bar{Q}(d)$, during injection.
    Positive value indicates the flow is in cranial direction and negative value indicates caudally directed flow.
    Below the injection site ($d>48$ cm), the stronger caudally directed cycle-averaged flow in the rigid-wall simulation carries the drug farther caudally than that in the FSI simulation.
    }
    \label{fig:during_inj_L3}
\end{figure}
Fig.~\ref{fig:during_inj_L3}a shows concentration isovolumes predicted by the rigid-wall and FSI simulations during the injection phase.
The axial coordinate $d$ measures distance from the foramen magnum and increases in the caudal direction, with $d=60.2~\mathrm{cm}$ at the caudal end of the SAS.
We use $c=0.01$ as a concentration threshold and define isovolume as $\Omega_c(t)=\left\{\bm{x}\in\Omega_f(t):c(\bm{x},t)\geq 0.01\right\}.$
The minimum and maximum axial coordinates of the $c=0.01$ isosurface define the cranial and caudal drug fronts, respectively.
As injection proceeds, the rigid-wall simulation predicts greater caudal advance of the drug plume than the FSI simulation, whereas the FSI simulation predicts greater cranial advance than the rigid-wall simulation.
To quantify the difference in the axial drug distribution predictions, we define the cross-section integrated concentration
\begin{equation*}
    c_{\mathrm{net}}(d,t) = \int_{\Gamma_d(t)} c(\bm{x},t)\,\mathrm{d}A,
\end{equation*}
where $\Gamma_d$ denotes the SAS cross-section at axial location $z=-d$. 
The $c_{\mathrm{net}}$ profiles show that the rigid-wall simulation predicts a more caudally shifted drug distribution than the FSI simulation; see Fig.~\ref{fig:during_inj_L3}b.
In the rigid-wall simulation, the injected volume displaces CSF toward the caudal outlet to satisfy mass conservation, and this flow carries the drug farther down the spinal canal.
In the FSI simulation, the surrounding tissue deforms to accommodate the injected volume, leading to smaller caudal drug displacements below the injection site.
Fig.~\ref{fig:during_inj_L3}c compares how the two simulations accommodate the injected volume, using the cycle-averaged flow rate,
\begin{equation}
    \bar{Q}(d)=\frac{1}{T_c} \int_{t_0}^{t_0+T_c} \int_{\Gamma_d} v_z \,\mathrm{d}a \,\mathrm{d}t,
\end{equation}
where $v_z$ is the $z$-component of the velocity and $t_0$ is any time after the flow becomes quasi-periodic.
In the rigid-wall simulation, $\bar{Q}=-5~\mathrm{mL/min}$ below the injection site, with a magnitude equal to the injection rate (Fig.~\ref{fig:during_inj_L3}c). 
We can also see that it remains uniform and is greater in magnitude than $\bar{Q}$ predicted by the FSI simulation.

\begin{figure}
    \centering
    \includegraphics[width=\linewidth]{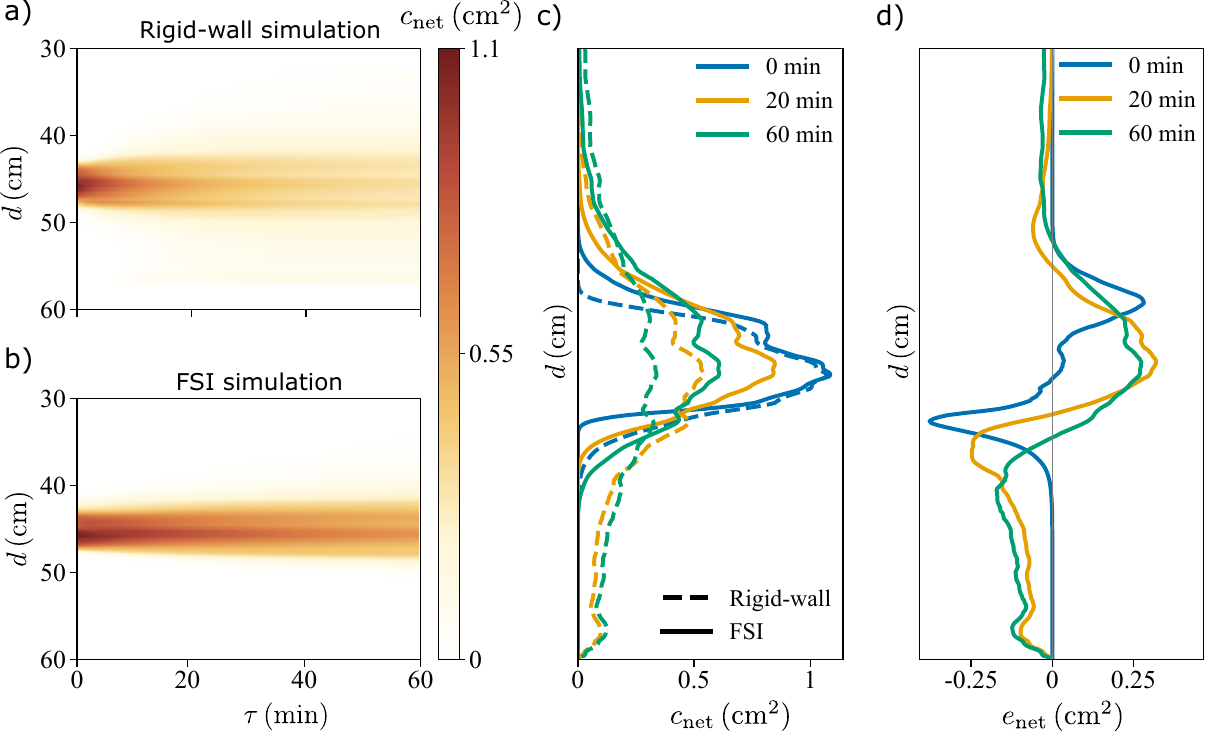}
    \caption{
    a), b) Spatiotemporal evolution of the cross-sectional net concentration
    $c_{\mathrm{net}}$ predicted by the rigid-wall and FSI simulations, respectively.
    c) $c_{\mathrm{net}}$ profiles predicted by the rigid-wall simulation (dashed curves) and the FSI simulation (solid curves) at selected times.
    d) Difference between concentration predictions in the FSI and rigid-wall simulations, $e_{\mathrm{net}}=c_{\mathrm{net}}^{\mathrm{FSI}}-c_{\mathrm{net}}^{\mathrm{RW}}$. Negative values of $e_{\mathrm{net}}$ for example in lumbar region indicate FSI simulations predict smaller drug mass than rigid-wall (RW) simulations at that location. 
    }
    \label{fig:fsi_vs_rw}
\end{figure}

Post-injection, the CSF flow becomes quasi-periodic, and the net flow through every cross-section vanishes over a cardiac cycle, $\bar{Q}(d)=0$ for all $d$.
In the FSI simulation, this follows from mass conservation in the closed canal: because the CSF is incompressible and the caudal end is closed, the flow through $\Gamma_d$ equals the rate of change of the SAS volume caudal to $\Gamma_d$.
When $\bm{u}$ is periodic, this volume returns to the same value after each cardiac cycle, so no net CSF volume crosses $\Gamma_d$.
In the rigid-wall simulation, $\bar{Q}(d)$ equals the cycle average of the prescribed inflow, which is zero.
Although $\bar{Q}(d)=0$, the cycle-averaged velocity is locally nonzero and contributes to drug transport~\cite{lawrence2019dispersion}.
To quantify this flow, we integrate the cranially and caudally directed parts of the Eulerian cycle-averaged axial velocity separately over $\Gamma_d$ (Appendix~\ref{app:tissue_deform_steady_streaming}),
\begin{equation}
\begin{alignedat}{1}
Q^{\mathrm{cra}}_{\mathrm{SS}}(d) &= \int_{\Gamma_d} \max\left( \frac{1}{T_c} \int_{t_0}^{t_0+T_c} v_z(\bm{x},t) \,\mathrm{d}t, 0 \right)\,\mathrm{d}A, \\[1ex]
Q^{\mathrm{cau}}_{\mathrm{SS}}(d) &= \int_{\Gamma_d} \min\left( \frac{1}{T_c} \int_{t_0}^{t_0+T_c} v_z(\bm{x},t) \,\mathrm{d}t, 0 \right)\,\mathrm{d}A.
\end{alignedat}
\label{eq:mean_ESS_velocity}
\end{equation}
Since $\bar{Q}(d)=0$, $Q_{\mathrm{SS}}^{\mathrm{cra}}+Q_{\mathrm{SS}}^{\mathrm{cau}}=0$.

Figs.~\ref{fig:fsi_vs_rw}a and~\ref{fig:fsi_vs_rw}b show the spatiotemporal evolution of $c_{\mathrm{net}}$ post-injection, predicted by the rigid-wall and FSI simulations, respectively. For simplicity, we define the post-injection time as $\tau=t-1~\mathrm{min}$, for $t>1~\mathrm{min}$.
Post-injection, the rigid-wall simulation predicts greater drug spread in the caudal direction than the FSI simulation.
At $\tau=10~\mathrm{min}$, the caudal drug front ($c=0.01$) is at $d=51~\mathrm{cm}$ in the FSI simulation, whereas it reaches the caudal end ($d=60.2~\mathrm{cm}$) in the rigid-wall simulation.

The disagreement between the rigid-wall and FSI predictions grows post-injection until $\tau=1$ h. 
We quantify this disagreement using relative $L^2$ difference between the rigid-wall and FSI predictions defined as
\begin{equation}
\% \Delta c_{\mathrm{net}}(\tau)
=
\left[
\frac{
\int_{z_{\mathrm{min}}}^{0}
\left(
c_{\mathrm{net}}^{\mathrm{FSI}}(z,\tau)
-
c_{\mathrm{net}}^{\mathrm{RW}}(z,\tau)
\right)^2
\,\mathrm{d}z
}{
\int_{z_{\mathrm{min}}}^{0}
c_{\mathrm{net}}^{\mathrm{FSI}}(z,\tau)^2
\,\mathrm{d}z
}
\right]^{1/2}
\times 100,
\end{equation}
where
$z_{\min}=-60.2~\mathrm{cm}$ is the $z$-coordinate of caudal end.
The relative difference increases from $\% \Delta c_{\mathrm{net}}(\tau=0)=26.2\%$ at the end of injection to $\% \Delta c_{\mathrm{net}}(20~\mathrm{min})=43\%$ and $\% \Delta c_{\mathrm{net}}(60~\mathrm{min})=47.75\%$.

In the rigid-wall simulation, the drug undergoes greater caudal redistribution compared to the FSI simulation. Fig.~\ref{fig:fsi_vs_rw}d plots the difference $e_{\mathrm{net}}(z,\tau)=c_{\mathrm{net}}^{\mathrm{FSI}}(z,\tau)-c_{\mathrm{net}}^{\mathrm{RW}}(z,\tau)$ at $\tau=0$, 20, and 60 min.
Negative values of $e_{\mathrm{net}}$ in the lumbosacral region indicate that rigid-wall simulation predicts greater drug transport into this region, whereas positive values identify regions where the FSI simulation predicts greater retention of drug than rigid-wall simulation.
\begin{figure}[!tbp]
\centering
\includegraphics[width=0.9\linewidth]{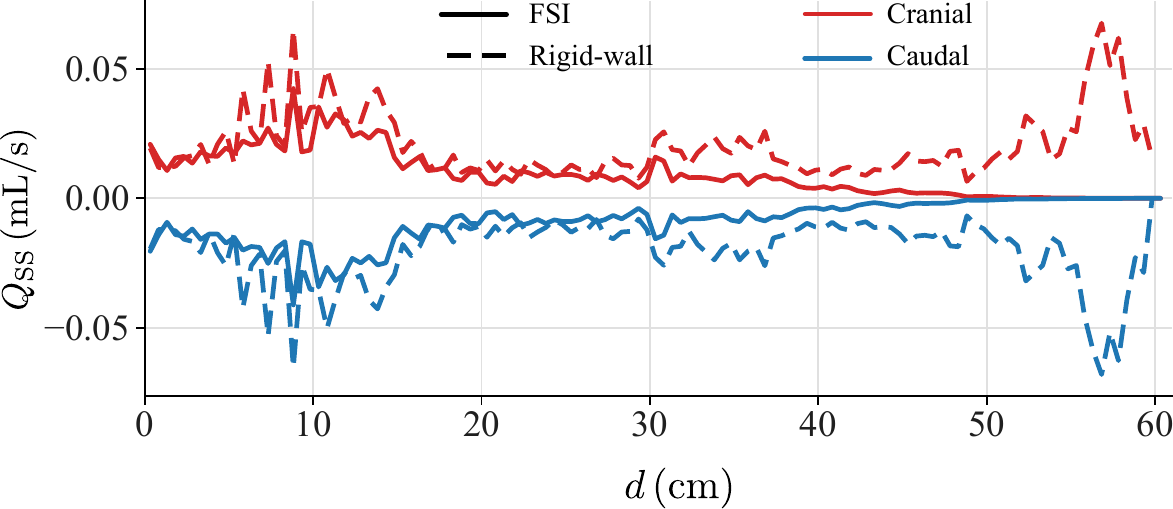}
\caption{
Cranial and caudal components of the cycle-averaged axial flow rate, denoted by $Q^{\mathrm{cra}}_{\mathrm{SS}}$ and $Q^{\mathrm{cau}}_{\mathrm{SS}}$, respectively, along the spinal canal.
Solid and dashed curves denote the FSI and rigid-wall simulations, respectively.
The largest difference occurs in the lumbosacral region, where the rigid-wall simulation predicts stronger cycle-averaged flow than the FSI simulation.
}
\label{fig:strength_of_ss}
\end{figure}
This greater caudal spread agrees with the larger steady streaming ($Q_{\mathrm{SS}}$) predicted by the rigid-wall simulation in the lumbar and sacral regions (Fig.~\ref{fig:strength_of_ss}).

\subsection{Compliance effects on drug transport vary with injection location}

Compliance substantially alters the predicted drug distribution after L3 injection.
Recent studies suggest that injecting at a more cranial level can increase cranial drug delivery~\cite{sun2020intrathecal,duclos2023id}, which makes injection location a key parameter in intrathecal delivery.
To determine whether compliance effects depend on injection location, we repeat the FSI and rigid-wall simulations at the T3 level ($d=18.2$ cm).
Clinically, thoracic intrathecal delivery typically uses a catheter introduced through a lumbar puncture and advanced to the thoracic region.
Here, we use the same needle configuration as in the L3 simulation so that the two cases differ only in injection location.

\begin{figure}[!tbp]
    \centering
    \includegraphics[width=\linewidth]{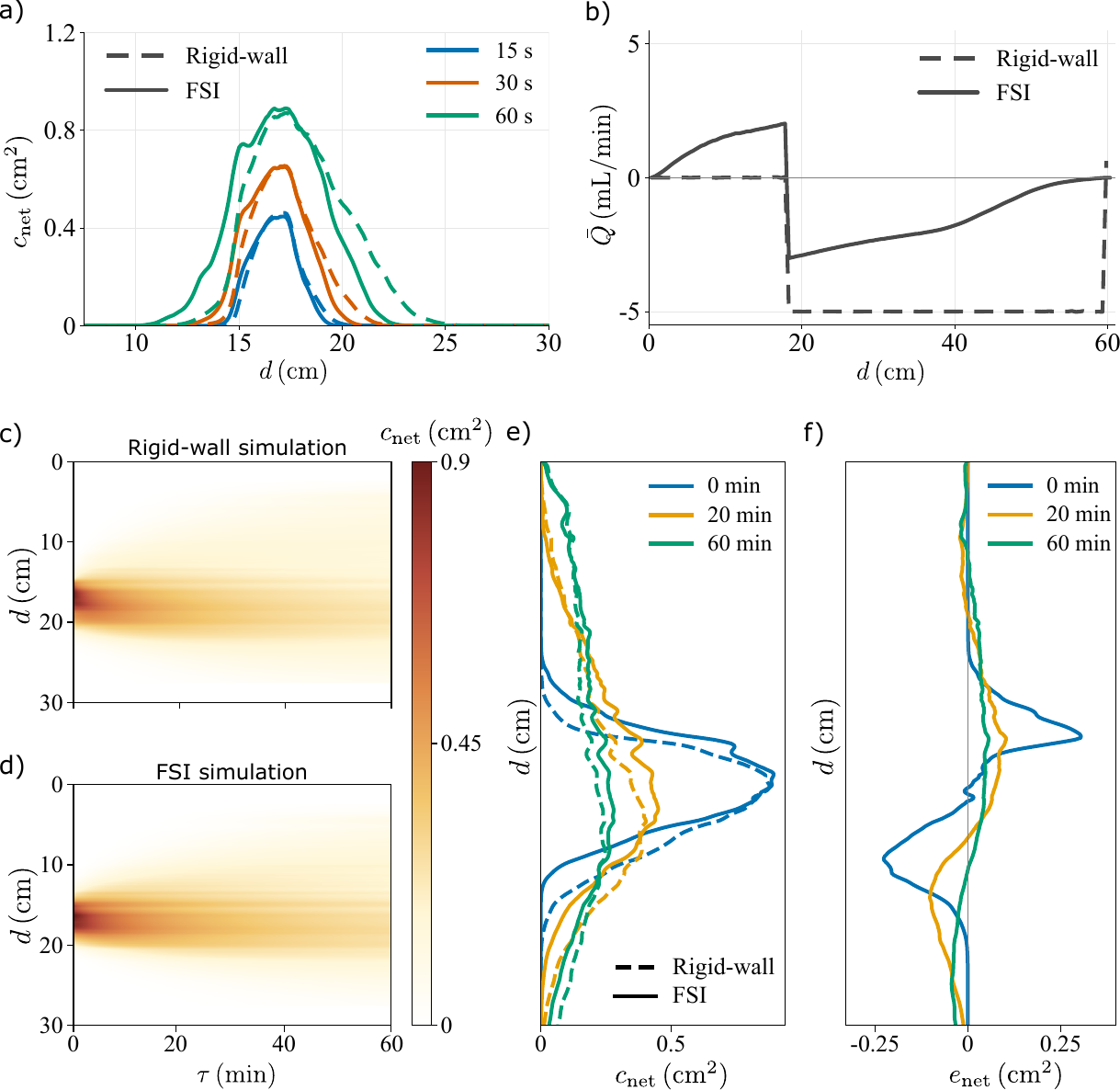}
    \caption{
    a) Comparison of $c_{\mathrm{net}}$ during injection at $t=15$, 30, and 60~s, as predicted by the rigid-wall (dashed lines) and FSI simulations (solid lines).
    b) Net cycle-averaged CSF flow-rate profiles, $\bar{Q}$, predicted by the rigid-wall (dashed) and FSI (solid) simulations. In the rigid-wall simulation, $\bar{Q}$ caudal to the injection site is uniform and equal to minus the injection flow rate.
    c) and d) Spatiotemporal evolution of $c_{\mathrm{net}}$ after T3 injection in the rigid-wall and FSI simulations, respectively.
    e) Axial profiles of $c_{\mathrm{net}}$ at $\tau=0$, 20, and 60~min. Dashed and solid lines denote the rigid-wall and FSI predictions, respectively.
    f) Difference between the concentration predictions,
    $e_{\mathrm{net}}=c_{\mathrm{net}}^{\mathrm{FSI}}-c_{\mathrm{net}}^{\mathrm{RW}}$,
    at the same times. 
    }
    \label{fig:T3_result}
\end{figure}

Fig.~\ref{fig:T3_result}a compares the predictions of $c_{\mathrm{net}}$ during T3 injection. 
%
The rigid-wall and FSI simulations accommodate the injected volume differently, regardless of the injection location.
In the rigid-wall simulation, the cycle-averaged axial flow rate is $\bar{Q}=-5~\mathrm{mL/min}$ caudal to the injection site, whereas the magnitude of caudally directed flow decreases towards caudal end in the FSI simulation (Fig.~\ref{fig:T3_result}b).
The greater caudal flow in the rigid-wall simulation advects the drug farther caudally by the end of injection compared to that in FSI simulation.

Figs.~\ref{fig:T3_result}c and~\ref{fig:T3_result}d show the post-injection evolution of $c_{\mathrm{net}}$ for the T3 injection, predicted by the rigid-wall and FSI simulations, respectively.
Fig.~\ref{fig:T3_result}e compares profiles of $c_{\mathrm{net}}$ at $\tau=0$, 20, and 60~min.
The relative $L^2$ difference in $c_{\mathrm{net}}$ between the FSI and rigid-wall predictions decreases from 28.6\% at $\tau=0~\mathrm{min}$ to 19\% at $\tau=1~\mathrm{h}$.
The magnitude of $e_{\mathrm{net}}$ also decreases on both sides of the injection site (Fig.~\ref{fig:T3_result}f).
Thus, unlike in L3 injection, post-injection drug redistribution in T3 injection reduces the difference between the rigid-wall and FSI simulation predictions.

To quantify the cranial and caudal contributions to axial spreading, we compute cranial and caudal spreading moments relative to the injection point, located at $z=z_{\mathrm{inj}}$.
The cranial and caudal spreading moments are defined as
\begin{equation}
    \sigma^{\mathrm{cra}}(\tau)^2
    =
    \frac{
    \int_{z_{\mathrm{inj}}}^{0}
    (z-z_{\mathrm{inj}})^2 c_{\mathrm{net}}(z,\tau)\,\mathrm{d}z
    }{
    \int_{z_{\min}}^{0}
    c_{\mathrm{net}}(z,\tau)\,\mathrm{d}z
    },
    \quad
    \sigma^{\mathrm{cau}}(\tau)^2
    =
    \frac{
    \int_{z_{\min}}^{z_{\mathrm{inj}}}
    (z-z_{\mathrm{inj}})^2 c_{\mathrm{net}}(z,\tau)\,\mathrm{d}z
    }{
    \int_{z_{\min}}^{0}
    c_{\mathrm{net}}(z,\tau)\,\mathrm{d}z
    }.
\end{equation}

\begin{figure}
    \centering
    \includegraphics[width=\linewidth]{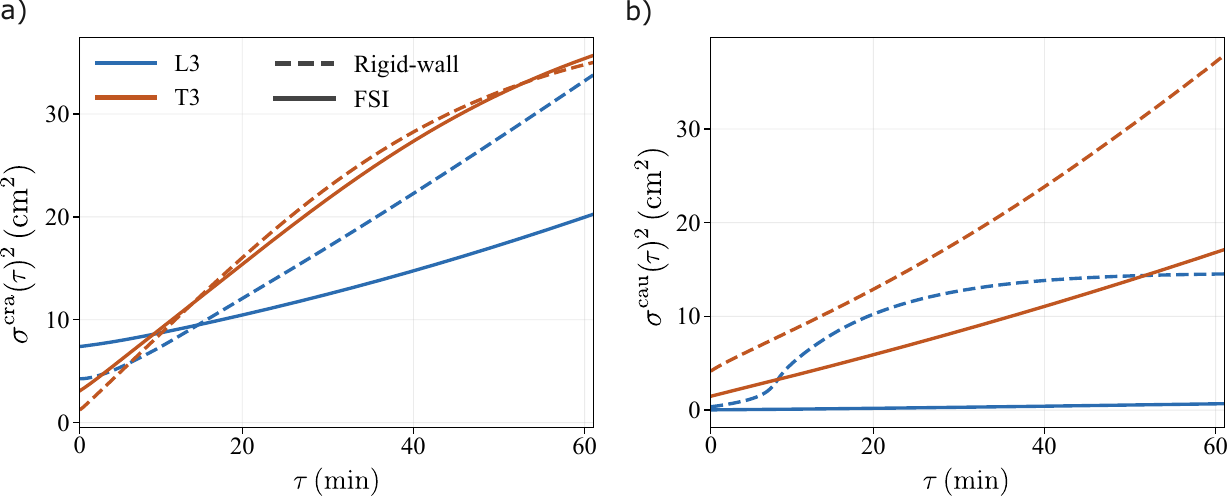}
    \caption{
    a) Cranial and b) caudal spreading moments relative to the injection point with respect to post-injection time $\tau$. Blue and orange curves denote L3 and T3 injection, respectively. Solid lines denote predictions by FSI simulations, and dashed lines denote those by rigid-wall simulations.
    }
    \label{fig:moments}
\end{figure}

Figs.~\ref{fig:moments}a and~\ref{fig:moments}b plot the time evolution of the cranial and caudal spreading moments, respectively.
At $\tau=1~\mathrm{h}$ after T3 injection, the FSI and rigid-wall predictions differ by 1.9\% in $(\sigma^{\mathrm{cra}})^2$ and 121\% in $(\sigma^{\mathrm{cau}})^2$.
At $\tau=1~\mathrm{h}$ after L3 injection, the rigid-wall simulation predicts a value of $(\sigma^{\mathrm{cau}})^2$ approximately 20 times that predicted by the FSI simulation.
Therefore compliance effects are spatially nonuniform and direction dependent, with the largest relative discrepancy in the caudal spreading moment after L3 injection.

\subsection{Tissue stiffness modulates drug spreading}
The stiffness of spinal tissues, is not well established and may vary among individuals.
Because tissue stiffness affects deformation and CSF flow, we test whether varying $E$ within a physiologically plausible range alters post-injection drug redistribution.
We run FSI simulations with different Young's moduli $E=150$, $200$, and $225~\mathrm{kPa}$, while keeping all other parameters the same as in the baseline simulation with $E=100~\mathrm{kPa}$.
The simulations predict pulse-wave speeds of approximately $2$--$4.5~\mathrm{m/s}$ across the Young's moduli, which lies within the in vivo range of $4.6\pm1.7~\mathrm{m/s}$ reported in~\cite{kalata2009mr}.

\begin{figure}
    \centering
    \includegraphics[width=\linewidth]{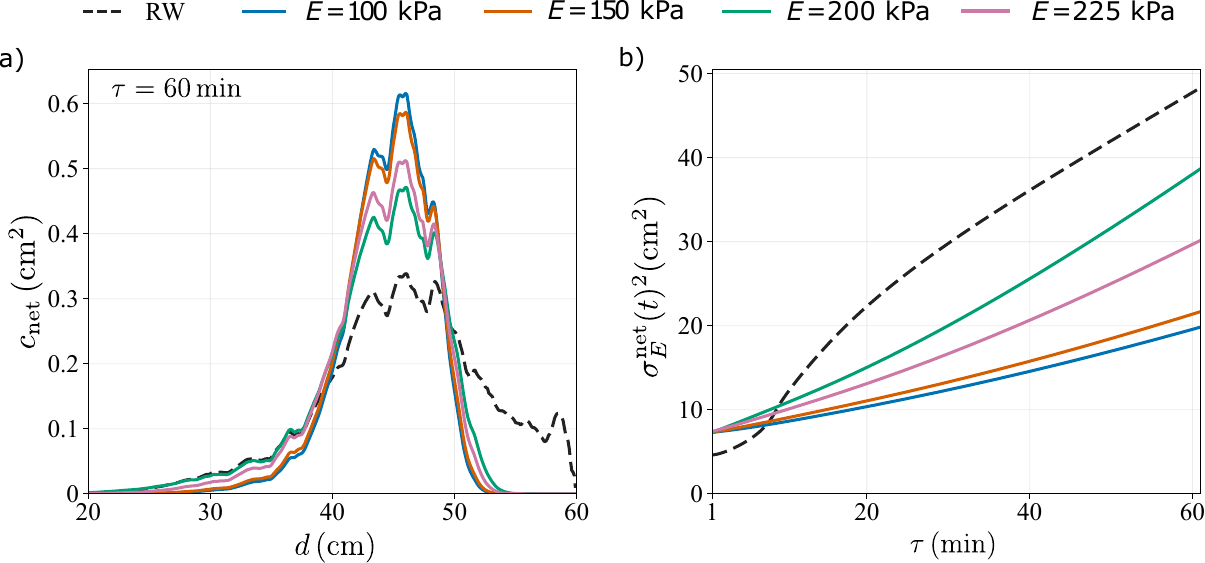}
    \caption{Effect of tissue Young's modulus, $E$, on post-injection drug redistribution. a) Spatial distribution of $c_{\mathrm{net}}$ at $\tau=60~\mathrm{min}$. Solid curves denote the FSI simulations, and the dashed curve denotes the rigid-wall simulation (RW). b) Net spreading moment, $\sigma^{\mathrm{net}}_E(\tau)^2$, over time. The one-hour spreading rates follow $S_{100}^{\mathrm{1\,h}}<S_{150}^{\mathrm{1\,h}}<S_{225}^{\mathrm{1\,h}}<S_{200}^{\mathrm{1\,h}}<S_{RW}^{\mathrm{1\,h}}$.}
    \label{fig:res3}
\end{figure}

Fig.~\ref{fig:res3}a compares the $c_{\mathrm{net}}$ profiles predicted by the FSI simulations and the rigid-wall simulation at $\tau=60~\mathrm{min}$.
The relative $L^2$ difference in $c_{\mathrm{net}}$ from the $E=100~\mathrm{kPa}$ profile is $4.2\%$, $22.3\%$, and $15.3\%$ for $E=150$, $200$, and $225~\mathrm{kPa}$, respectively.

We quantitatively compare the drug spread predicted in the FSI and rigid-wall simulations using the net spreading moment of $c_{\mathrm{net}}$ relative to the injection site.
For the simulation with tissue Young's modulus $E$, we define the net spreading moment at time $\tau$ as
\begin{equation}
\sigma^{\mathrm{net}}_E(\tau)^2
=
\sigma^{\mathrm{cra}}_E(\tau)^2
+
\sigma^{\mathrm{cau}}_E(\tau)^2,
\end{equation}
where $\sigma^{\mathrm{cra}}_E$ and $\sigma^{\mathrm{cau}}_E$ denote the cranial and caudal spreading moments, respectively. We then define the average spreading rate from the initial state to time $\tau$ as
\begin{equation}
    S_E^{\tau} =
    \frac{
    \sigma^{\mathrm{net}}_E(\tau)^2
    -
    \sigma^{\mathrm{net}}_E(0)^2
    }{\tau}.
\end{equation}
The one-hour spreading rate varies non-monotonically with tissue stiffness: $S_{100}^{\mathrm{1\,h}}=0.35$,
$S_{150}^{\mathrm{1\,h}}=0.4$,
$S_{225}^{\mathrm{1\,h}}=0.63$, and
$S_{200}^{\mathrm{1\,h}}=0.87~\mathrm{mm^2/s}$
(see Fig.~\ref{fig:res3}b).

\begin{figure}[!t]
    \centering
    \includegraphics[width=\linewidth]{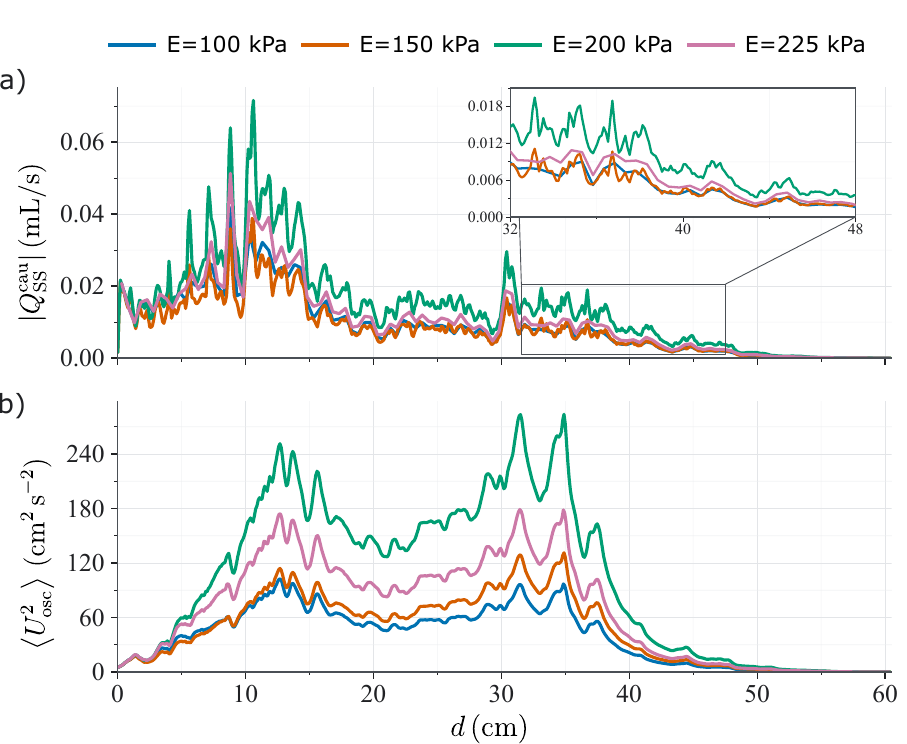}
    \caption{
    Effect of tissue Young's modulus, $E$, on a) the magnitude of caudal cycle-averaged flow, $|Q_{\mathrm{SS}}^{\mathrm{cau}}(d)|$, and b) the mean-square cross-section-averaged oscillatory velocity, $\langle U_{\mathrm{osc}}^2\rangle(d)$, with respect to distance from the foramen magnum, $d$ (cm).
    } 
    \label{fig:flow_stiffness}
\end{figure}

The non-monotonic variation of $S_E$ follows the same trend with $E$ as the magnitude of caudal cycle-averaged flow rate, $|Q_{\mathrm{SS}}^{\mathrm{cau}}|$ (Fig.~\ref{fig:flow_stiffness}a). 
Since steady streaming results from nonlinear rectification of the underlying oscillatory flow, with contributions from convective inertia and deformation of the compliant boundaries~\cite{sanchez_bulk_2018}, we next examine how tissue Young's modulus affects the oscillatory CSF flow.
We characterize oscillatory flow strength using the mean-square cross-section-averaged axial velocity,
\begin{equation}
\left\langle U_{\mathrm{osc}}^2 \right\rangle(d)
=
\frac{1}{T_c}
\int_{t_0}^{t_0+T_c}
\left(
\frac{
\displaystyle\int_{\Gamma_d(t)}
v_z(\bm{x},t)\,\mathrm{d}A
}{
\displaystyle\int_{\Gamma_d(t)}
\mathrm{d}A
}
\right)^2
\mathrm{d}t.
\end{equation}
In the region containing most of the drug, $d\approx30\text{-}50$ cm, the oscillatory flow strength follows the same non-monotonic trend with $E$ as $|Q_{\mathrm{SS}}^{\mathrm{cau}}|$ (Fig.~\ref{fig:flow_stiffness}b). This suggests that changes in oscillatory flow strength contribute to the stiffness dependence of steady streaming. 
Non-monotonic cycle-averaged flow has also
been predicted in elastic tubes, where geometric nonlinearities associated with wall
deformation and advective inertia produce a nonzero cycle-averaged flow~\cite{zhang2024elasto}.
Although they study pressure-driven flow in elastic tube with an open outlet, it shows that wall elasticity and fluid inertia can rectify to produce a non-monotonic cycle-averaged flow response.

An important point is that increasing tissue Young's modulus does not make the drug concentration distribution prediction by the FSI simulations approach that predicted by the rigid-wall simulation.
The one-hour spreading rate remains less than $S_{\mathrm{RW}}^{\mathrm{1\,h}}=1.21~\mathrm{mm^2/s}$ for all the FSI simulations.
In the FSI simulations, because the fluid is incompressible and the caudal end is closed, tissue deformation accommodates the imposed CSF volume displacement irrespective of its Young's modulus, and the axial flow rate varies along the canal, reaching zero at the caudal end.
In the rigid-wall model, the open caudal boundary allows CSF to enter and leave the canal without tissue deformation.
Increasing stiffness therefore cannot recover the rigid-wall prediction because the two models retain fundamentally different volume-balance mechanisms.

\section{Discussion}

In this study, we investigate the effects of tissue compliance on intrathecal drug transport. 
Modeling tissue compliance enables us to represent the spinal canal with a closed caudal end while predicting the deformation of the surrounding tissues. 
We use fluid-structure interaction (FSI) methods to predict CSF flow, tissue deformation, and the resulting drug transport. 
By comparing the predictions from FSI and rigid-wall simulations, we quantify how tissue compliance affects drug transport.
Our results show that the FSI simulations predict slower drug spreading than the rigid-wall simulations, particularly when the drug is in the lumbar region.
The effects of compliance are spatially heterogeneous and depend on tissue stiffness.

During injection, the rigid-wall and FSI simulations predict different drug transport primarily because they accommodate the infused volume differently within the subarachnoid space.
Because the injection occurs over a short timescale (1~min), the differences in volume accommodation mechanism in FSI and rigid-wall simulations influence drug transport more strongly than the differences in physiological CSF flow.

Post-injection drug redistribution occurs under physiological oscillatory CSF motion.
We use the cranial and caudal components of the Eulerian steady-streaming flow rate to interpret regional differences in drug spreading.
Although Lagrangian steady streaming is more directly related to long-time solute transport~\cite{lawrence2019dispersion,parras2025reduced}, it is sensitive to particle trajectories leaving the computational domain at the caudal end, which makes direct comparison between the FSI and rigid-wall simulations difficult.
In the FSI simulation, the Eulerian and Lagrangian descriptions show similar axial variation, although the Lagrangian magnitude is smaller (Appendix~\ref{app:tissue_deform_steady_streaming}).
The FSI and rigid-wall simulations differ most in their predictions of steady streaming in the lumbar and sacral regions, where the FSI simulation captures the craniocaudal decay of CSF flow but the rigid-wall simulation does not.
The rigid-wall simulation predicts greater caudal redistribution than the FSI simulation, consistent with the corresponding differences in spatial patterns of steady streaming.
These findings are particularly relevant to adult intrathecal delivery, as injections are commonly performed at lower lumbar levels where tissue compliance affects the predicted drug redistribution.

Our FSI simulation predictions are qualitatively consistent with experimental observations of intrathecal tracer transport.
After lumbar injection, the FSI simulation predicts greater cranial than caudal drug redistribution, whereas the rigid-wall simulation predicts substantially greater caudal redistribution than the FSI simulation.
Radionuclide cisternography similarly shows greater cranial than caudal tracer progression at 30~min and 3~h after lumbar injection~\cite{greitz1996proposed}.
A similar pattern was observed in a deformable in vitro CNS model, where trypan blue spread farther in the cranial direction than in the caudal direction~\cite{ayansiji2023determination}.
Although these studies used different tracers and infusion conditions, the preferential cranial transport agrees qualitatively with our FSI predictions.

Ref.~\cite{verma2020intrathecal} provides a quantitative comparison of regional tracer distribution at $1~\mathrm{h}$ after lumbar intrathecal administration.
For the $5~\mathrm{mL}$ injection volume considered in our simulations, Ref.~\cite{verma2020intrathecal} reports a lumbosacral activity fraction of $52.7\pm13.7\%$ (mean $\pm$ standard deviation).
To compare with this measurement, we compute the lumbosacral mass fraction as
$M_{\mathrm{LS}}=100\times\int_{\Omega^f_{\mathrm{LS}}}c\,\mathrm{d}V/\int_{\Omega^f}c\,\mathrm{d}V $,
where $\Omega^f_{\mathrm{LS}}$ denotes the lumbosacral CSF region.
At 1~h, the FSI simulations predict $M_{\mathrm{LS}}=65.9\text{--}73.7\%$ across the tested Young's moduli, comparable to the in vivo measurement.
Because the drug remains concentrated in the lumbar region, the mass fraction $M_{\mathrm{LS}}$ is sensitive to the definition of the lumbosacral boundaries, which may differ between our study and Ref.~\cite{verma2020intrathecal}. 
%

Previous studies have also reported limitations of rigid in vitro models in predicting solute transport near the caudal end~\cite{seiner2022investigation,burla2024evaluating}.
Ref.~\cite{seiner2022investigation} noted that rigid models do not reproduce the attenuation of CSF pulsations toward the caudal end, which can affect predictions of solute dispersion in this region.
We observe the same limitation in our rigid-wall simulation, which predicts stronger oscillatory CSF flow in the lower spine and greater caudal drug redistribution.
More recently, Ref.~\cite{khani20253d} compared tracer transport in a rigid digital model, a rigid benchtop model, and a closed model with prescribed wall motion.
The rigid digital and benchtop models showed similar tracer dispersion and greater drug spreading than the model with prescribed wall motion.
These results further show that accounting for spinal boundary motion can reduce predicted drug spreading relative to rigid-wall models.

Several experimental studies have reported cranial tracer transit after lumbar intrathecal administration, but quantitative comparison is difficult because they do not provide a mapping from image intensity to tracer concentration.
Ref.~\cite{watts2019measuring} used quantitative $T_1$ mapping to estimate gadobutrol concentrations and reported tracer arrival in the cisterna magna within approximately 1-3~h.
For comparison, we selected $0.1~\mathrm{mmol/L}$, the approximate peak cortical concentration reported by Ref.~\cite{watts2019measuring}, and $0.01~\mathrm{mmol/L}$, one order of magnitude lower, as representative concentration thresholds.
Normalizing these thresholds by the injected gadobutrol concentration, $C_0=1~\mathrm{mmol/mL}=10^3~\mathrm{mmol/L}$, gives $c=10^{-4}$ and $10^{-5}$, respectively.
In our FSI simulation with $E=100$ kPa, which we extended beyond 1~h for this comparison, the concentration fronts, $c=10^{-5}$ and $10^{-4}$ reach the foramen magnum at 1~h~43~min and 2~h~21~min, respectively. 
The foramen magnum is anatomically adjacent to the cisterna magna, and both times fall within the 1-3~h cisterna magna arrival window reported in vivo.
This agreement supports the predicted transport timescale, although differences in tracer properties, anatomy, and experimental conditions limit direct quantitative comparison.

Our FSI model further shows that tissue stiffness modulates post-injection drug transport.
Across the Young's moduli considered, the one-hour spreading rate varies by approximately a factor of 2.5, with all other parameters fixed.
The stiffness-dependent changes in drug spreading follow corresponding changes in oscillatory CSF flow and steady streaming.
These differences in spreading rate suggest that subject-specific tissue compliance may matter for quantitative predictions of intrathecal drug distribution.

Our model can be extended in several directions.
First, we considered only one subject geometry and inflow waveform. Although drug spread may vary across subjects, the craniocaudal decay of CSF pulsations and its effect on drug transport are expected to remain qualitatively similar.
Second, we represented the dura mater and epidural fat as a uniform 4~mm layer with a single effective stiffness and neglected mechanical support from the vertebral canal. Future FSI models could account for the distribution of epidural fat and mechanical support from the vertebral canal as experimental data become available.
We did not include drug clearance, tissue uptake and binding in our model to isolate the effects of compliance. When simulating transport over longer timescales, these mechanisms can significantly influence drug distribution.
The effect of cord and nerve-root motion on drug transport remains to be tested. We treated the spinal cord and nerve roots as rigid and stationary. In vivo, the spinal cord and nerve roots move~\cite{cai2007evaluation}, which can influence steady streaming, and the deformability of the cord would add to the compliance of the subarachnoid space. 
Finally, our simulations include only cardiac-driven CSF motion. Respiratory-induced CSF flow~\cite{aktas2019spinal,yildiz2017quantifying}, venous plexus pulsations in the epidural space, and pressure-driven craniospinal exchange~\cite{li2026mechanistic} could alter CSF flow mechanisms and drug transport.

\backmatter

\section*{Declarations}

\noindent\textbf{Funding} \\
This work was partially supported by Eli Lilly and Company (United States).

\vspace{0.5em}
\noindent\textbf{Competing Interests} \\
This research was partially supported by Eli Lilly and Company (United States).

\vspace{0.5em}
\noindent\textbf{Declaration of AI use in writing process} \\
The authors used AI tools solely to improve grammar and readability. The authors hold full responsibility for the final content of the manuscript.

\vspace{0.5em}
\noindent\textbf{Ethics Approval and Consent to Participate} \\
Not applicable.

\vspace{0.5em}
\noindent\textbf{Consent for Publication} \\
All authors have approved the submission of this manuscript. The content of this manuscript has not been published or submitted for publication elsewhere.

\vspace{0.5em}
\noindent\textbf{Data Availability} \\
The data supporting the findings of this study are available within the paper.

\begin{appendices}

\section{Computational method}
\label{app:computational_method}
\subsection{Arbitrary Lagrangian Eulerian (ALE) formulation of the fluid problem}\label{sec:ale_fluid}
We adopt the ALE formulation from \cite{putluru2025mixed}, in which the computational domain is described in a fixed referential configuration. The spatial domain is obtained by deforming the referential domain by the mesh displacement $\widehat{\bm{u}}(\cdot , t )$. The strong form of the CSF flow problem in the ALE description is,
\begin{alignat}{2}
    &\rho^f \bigg(\frac{\partial \bm{v}^f}{\partial t} \bigg|_{\widehat{\bm{x}}} + (\bm{v}^f-\widehat{\bm{v}})\cdot \nabla \bm{v}^f\bigg) - \nabla \cdot \bm{\sigma}^f = \bm{b}^f \qquad &\text{in } \Omega^f\times[0,T],\label{s:fluidale1}\\
    &\nabla \cdot \bm{v}^f = 0  \qquad &\text{in } \Omega^f\times[0,T].
    \label{s:fluidale2}
\end{alignat}
where the subscript $\widehat{\bm{x}}$ in $\frac{\partial \bm{v}^f}{\partial t} \big|_{\widehat{\bm{x}}}$ means the time derivative is taken holding the reference coordinates ($\widehat{\bm{x}}$) fixed.

\subsection{Weak formulation of the coupled FSI problem}\label{sec:weak_fsi}
We write the weak form using trial and test functions defined on the full computational domain $\Omega=\Omega^f\cup\Omega^s$. We call $\bm{\mathscr V}_\Omega$ and $\mathscr Q_\Omega$ the velocity and pressure function spaces defined on $\Omega$. 
We employ a monolithic formulation by using the same trial velocity $\bm{v}$ and test function $\bm{w}$ for both the fluid and solid subdomains, which automatically enforces kinematic compatibility at $\Gamma^{fs}$. The displacement field follows from the velocity through $\bm{v}=\partial_t \bm{u}\rvert_{\bm{X}}$.

The weak form of the coupled FSI problem is: Find $\bm{v}\in \bm{\mathscr V}_{\Omega}$, $p \in \mathscr{Q}_\Omega$, such that, for all $ \bm{w} \in \bm{\mathscr V}_\Omega $, and for all $ q \in \mathscr{Q}_\Omega$,
\begin{alignat}{2}
    G_{\mathrm{FSI}} & = \int_{\Omega^f} \bm{w} \cdot \rho^f \frac{\partial \bm{v}}{\partial t} \bigg|_{\widehat{\bm{x}}} \, \mathrm{d}v 
    + \int_{\Omega^f} \bm w \cdot \rho^f (\bm{v} -\widehat{\bm{v}}) \cdot \nabla \bm{v} \, \mathrm{d}v 
    + \int_{\Omega^f} \nabla \bm{w} : \bm{\sigma}^f \, \mathrm{d}v \nonumber \\
    & - \int_{\Omega^f} q \nabla \cdot \bm v \, \mathrm{d}v 
    - \int_{\Omega^f} \left((\bm{v} - \bm{\widehat{v}}) \cdot \nabla \bm{w} 
    + \nabla q \frac{1}{\rho^f} \right) \cdot \bm{v'} \, \mathrm{d}v 
    - \int_{\Omega^f} p' \nabla \cdot \bm{w} \, \mathrm{d}v \nonumber \\
    & +\int_{\Omega^f}\bm{w}\cdot\left((\bm{v}'\cdot\nabla)\bm{v}\right)\,\mathrm{d}v
    - \int_{\Omega^f} \nabla \bm{w} : (\bm{v}' \otimes \bm{v}') \frac{1}{\rho^f} \, \mathrm{d}v \nonumber \\
    & + \int_{\Omega^s_0} \bm{w} \cdot \rho_0 \partial_t \bm{v} \mid_{\bm{X}} \, \mathrm{d}V 
    + \int_{\Omega^s_0} \nabla_{\bm{X}} \bm{w} : \bm{P^s} \, \mathrm{d}V = 0.
    \label{eq:weak_ALE_FSI}
\end{alignat}
Here, $\mathrm{d}v$ and $\mathrm{d}V$ denote differential volume in the spatial and reference configurations, respectively. The terms involving the fine-scale velocity and pressure fields, $\bm{v}'$ and $p'$, respectively, arise from the variational multiscale (VMS) formulation~\cite{bazilevs_isogeometric_2008}. These fields are approximated as $\bm{v}'=-\tau_M\bm{r}_M$ and $p'=-\tau_C r_C$, where $\bm{r}_M$ and $r_C$ are the strong-form residuals of the coarse-scale momentum and mass-conservation equations, respectively. The stabilization parameters $\tau_M$ and $\tau_C$ are defined as
\begin{alignat}{2}
    \tau_M &= \left( \frac{4}{\Delta t^2}+ (\bm{v}-\widehat{\bm{v}})\cdot \bm{G}(\bm{v}-\widehat{\bm{v}})  + C_I (\nu^f)^2 \bm{G}:\bm{G} \right)^{-1/2},\\
    \tau_C &= \left(\tau_M \tr\bm{G}\right)^{-1},
\end{alignat}
where $\nu^f=\mu^f/\rho^f$ is the fluid's kinematic viscosity, $\Delta t$ is the
time-step size, and $C_I$ is a mesh-independent stabilization constant
associated with an element-wise inverse estimate~\cite{johnson1987numerical}. Here, we take $C_I=3$~\cite{wang2023photogrammetry}.
The tensor $\bm{G}$ is the element metric tensor obtained from the physical-parent element mapping.

\subsection{ALE formulation of transport problem}\label{sec:ale_transport}
Following the notation used in Appendix~\ref{sec:ale_fluid}, the strong form of transport problem Eq.~\eqref{eq:drug_strong} in the ALE description is written as, 
\begin{equation}
    \frac{\partial c}{\partial t} \bigg|_{\widehat{\bm x}} + c\nabla \cdot \widehat{\bm v} + \nabla \cdot (c \, (\bm v-\widehat{\bm v})) - \nabla \cdot (D\nabla c) = 0 \qquad \Omega^f \times [0,T].
    \label{eqn:ale_transport}
\end{equation}

\subsection{Weak formulation of the transport problem}
We derive the weak form of Eq.~\eqref{eqn:ale_transport} by multiplying it with a test function $s \in \mathscr{C}_\Omega$, integrating over the domain $\Omega^f$ and integrating by parts.
The Galerkin weak form of drug transport problem is numerically unstable for high Peclet number regimes. We therefore use SUPG-stabilized finite element formulation augmented by a discontinuity capturing (DC) operator. 
The stabilized weak form of the drug transport problem is: Find $c \in \mathscr{C}_{\Omega}$, such that, $ \forall \, s \in \mathscr{C}_{\Omega}$,
\begin{alignat}{2}
    G_{\text{tra}} & = 
    \int_{\Omega^f} s \, \frac{\partial c}{\partial t} \bigg|_{\widehat{\bm x}}\, \mathrm{d}v
    + \int_{\Omega^f} s \, c\nabla \cdot \widehat{\bm v} \, \mathrm{d}v
    - \int_{\Omega^f} \nabla s \cdot c \, (\bm v-\widehat{\bm v}) \, \mathrm{d}v \nonumber \\
    & + \int_{\Omega^f} \nabla s \cdot (D\nabla c) \, \mathrm{d}v 
    + \int_{\Gamma^f} s \, c \, (\bm v-\widehat{\bm v}) \cdot \bm{n} \, \mathrm{d}a
    - \int_{\Gamma^f} s \, D\nabla c  \cdot \bm{n} \, \mathrm{d}a \nonumber \\
    & + \int_{\Omega^f} \nabla s \cdot (\bm{v} - \widehat{\bm{v}}) \, \tau_{\mathrm{tra}} r_{\mathrm{tra}} \, \mathrm{d}v
    + \int_{\Omega^f} \nabla s \cdot \kappa_{DC} \nabla c \, \mathrm{d}v 
    =  0.
    \label{eq:weak_transport}
\end{alignat}
The penultimate term in Eq.~\eqref{eq:weak_transport} corresponds to SUPG stabilization. Following~\cite{lynch2020numerical}, the
stabilization parameter $\tau_{\mathrm{tra}}$ is given by
\begin{equation}
    \tau_{\mathrm{tra}} = \bigg(\frac{4}{\Delta t^2} + (\bm v-\widehat{\bm v})\cdot\bm G (\bm v-\widehat{\bm v}) + 9 D^2 \bm G:\bm G \bigg)^{-\frac{1}{2}}.
\end{equation}
Here, $r_{\mathrm{tra}}$
denotes the strong residual of the advective form of the transport equation,
\begin{equation}
    r_{\mathrm{tra}} = \frac{\partial c}{\partial t} \bigg|_{\widehat{\bm x}} + (\bm v - \widehat{\bm v} ) \cdot \nabla c - \nabla \cdot (D\nabla c).
\end{equation}
The last term in Eq.~\eqref{eq:weak_transport} is a discontinuity capturing (DC) operator. The DC operator is added to enhance the numerical stability of the algorithm when the mesh is coarse. In our formulation, $\kappa_{DC}$ is defined similarly to the YZ$\beta$ formulation~\cite{bazilevs2007yzbeta} with $\beta$ = 1. We use
\begin{equation}
    \kappa_{DC} =
    \min\bigg(\,
    \abs{r_{\mathrm{tra}}}
    \left(\nabla c \cdot \bm G \nabla c + \epsilon^2\right)^{-1/2},
    \frac{h\norm{\bm v-\widehat{\bm v}}}{2} \,
    \bigg),
\end{equation}
where $h$ is the maximum edge length of the element and $\epsilon$ is a small regularization constant near the relative machine roundoff error. Both the SUPG and DC terms involve the residuals of the strong form equations, which become negligible for fine meshes. 
Hence, the overall formulation retains higher-order consistency with scalar transport equations.

\subsection{Coupled momentum method for fluid-structure interaction (CMM-FSI)}
Solving the FSI problem with the ALE formulation is computationally expensive. After injection, the periodic boundary condition at the foramen magnum drives the CSF flow and tissue deformation to a quasi-periodic state. 
We terminate the ALE-FSI solve at quasi-periodicity and reuse the quasi-periodic response for subsequent cycles.

During injection, drug infusion prevents the system from reaching quasi-periodicity, while resolving the full injection window with the ALE-FSI method is computationally expensive. We therefore adopt the coupled momentum method of~\cite{figueroa2006coupled, li2026mechanistic} to model CSF dynamics and tissue compliance during the injection phase.

The coupled momentum method~\cite{figueroa2006coupled} introduces two simplifications relative to the ALE-FSI formulation.
First, the method assumes infinitesimal deformation, neglects geometric motion, and adopts linear elasticity. Second, the method reduces the volumetric solid to a linear elastic membrane.
The first simplification eliminates the ALE formulation and allows the equations to be solved in the Eulerian description on a fixed mesh. The second simplification reduces the number of degrees of freedom substantially by replacing the volumetric solid with a surface model under the assumption that 
\begin{equation}
    \Omega^s_0 \quad = \quad \Gamma^{fs}_0 \times [0,\zeta],
    \label{mapping:CMM}
\end{equation}
where $\zeta$ is the thickness of the surrounding tissue.
The elastodynamics equations for the linear membrane are
\begin{equation}
    \label{strong:linear_membrane}
    \rho^s_0 \frac{\partial^2\bm{u}}{\partial t^2}   - \nabla_{\Gamma}\cdot \bm{\sigma}^s_{\Gamma} = \bm{b}_0 \qquad \text{on} \, \Gamma^{fs}_0 \times [0,T_{\text{1min}}],
\end{equation}
where $\rho^s_0$ is the density of tissue, $\bm{b}_0$ is the body force. 
Here, $\nabla_{\Gamma} = \bm{I}_S\cdot \nabla$ denotes the surface gradient operator, where $\bm{I}_S = \bm{I}-\bm{N} \otimes \bm{N}$ is the surface projection tensor and $\bm{N}$ is the outward unit normal vector to $\Gamma^{fs}_0$. 

The Cauchy stress tensor $\bm{\sigma}^s_{\Gamma}$ is derived under a plane-stress assumption that neglects variation across the tissue thickness and includes transverse shear stiffness to stabilize the linear triangular elements. The resulting stress tensor takes the form:
\begin{equation}
\begin{alignedat}{2}
\bm{\sigma}^s_{\gammadown}
&= \lambda_{\gammadown} (\nabla_{\gammadown}\cdot \bm{u}) \bm{I}
&&+ \mu_{\gammadown}\,\operatorname{sym}\!\left(\bm{I}_{S} (\nabla_{\gammadown} \bm{u}) \bm{I}_{S}\right)
\\
&\quad
&&+ k_{\mathrm{sh}}\mu_{\gammadown}\,\operatorname{sym}\!\left(
\bm{I}_{N} (\nabla_{\gammadown} \bm{u}) \bm{I}_{S}
+ \bm{I}_{S} (\nabla_{\gammadown} \bm{u}) \bm{I}_{N}
\right).
\end{alignedat}
\end{equation}
Here $\lambda_{\Gamma}$ and $\mu_{\Gamma}$ denote the Lam\'e parameters of the two-dimensional solid and are selected based on the parameter study described in Appendix~\ref{app:cmm-fsi_param}. The tensor $\bm{I}_{N} = \bm{N} \otimes \bm{N}$ is the normal projection tensor. The terms involving $k_{\mathrm{sh}}$ correspond to transverse shear stabilization for linear triangular membrane elements.  Following~\cite{figueroa2006coupled}, we set $k_{\mathrm{sh}}=5/6$.

In the monolithic CMM-FSI formulation, the linear membrane response enters the fluid problem at the variational level as a Neumann traction boundary condition on a fixed mesh (see Appendix~\ref{weak_form:CMM-FSI}).
This coupling adds the wall effect directly to the fluid equations and keeps the computational cost close to that of rigid-wall simulations.

Due to its underlying assumptions, the CMM-FSI approach is lower fidelity than the ALE–FSI method. 
Because the injection phase is brief (1~min), physiological CSF motion has limited time to alter the transport field substantially. Therefore, the CMM-FSI method provides sufficiently accurate CSF velocity fields for modeling transport during this phase. We verify this approximation by comparing transport solutions obtained using CMM–FSI-derived velocity fields with those obtained using ALE–FSI-derived velocity and mesh-motion fields over a $30~\mathrm{s}$ injection window (Appendix~\ref{app:cmm-fsi_vs_ale-fsi}). The comparison shows good agreement in the concentration fields and in the transport metrics used in this study.

\subsection{Weak formulation of CMM-FSI}
\label{weak_form:CMM-FSI}
In CMM-FSI formulation, the weak form is written in terms of trial and test functions defined only on the fluid domain $\Omega_0^f$.
Accordingly, $\bm{\mathscr V}_{\Omega^f_0}$ and ${\mathscr Q}_{\Omega_0^f}$  denote the velocity and pressure function spaces defined on $\Omega_0^f$, respectively.
The membrane contribution enters through the fluid--solid interface $\Gamma_0^{fs}$ as a surface term.
We therefore use the same trial velocity $\bm{v}$ and test function $\bm{w}$ for both the SAS and the membrane, which yields a monolithic formulation and automatically enforces kinematic compatibility at $\Gamma^{fs}$.

The weak form corresponding to Eq.~\eqref{strong:linear_membrane} is: Find $\bm{v}\in \bm{\mathscr{V}}_{\Omega^f_0}$, $p \in \mathscr{Q}_{\Omega^f_0}$, such that, for all $ \bm{w} \in \bm{\mathscr{V}}_{\Omega^f_0}$, and for all $ q \in \mathscr{Q}_{\Omega^f_0}$,
\begin{alignat}{2}
    G_{\mathrm{CMM-FSI}} & = \int_{\Omega^f_0} \bm{w} \cdot \rho^f \frac{\partial \bm{v}}{\partial t} \, \mathrm{d}V 
    + \int_{\Omega^f_0} \bm w \cdot \rho^f \bm{v} \cdot \nabla \bm{v} \, \mathrm{d}V 
    + \int_{\Omega^f_0} \nabla \bm{w} : \bm{\sigma}^f \, \mathrm{d}V \nonumber \\
    & - \int_{\Omega^f_0} q \nabla \cdot \bm v \, \mathrm{d}V 
    - \int_{\Omega^f_0} \left(\bm{v} \cdot \nabla \bm{w} 
    + \nabla q \frac{1}{\rho^f} \right) \cdot \bm{v'} \, \mathrm{d}V 
    - \int_{\Omega^f_0} p' \nabla \cdot \bm{w} \, \mathrm{d}V \nonumber \\
    & + \int_{\Omega^f_0} \bm{w} \cdot \bm{v}' \cdot \nabla \bm v \, \mathrm{d}V 
    - \int_{\Omega^f_0} \nabla \bm{w} : (\bm{v}' \otimes \bm{v}') \frac{1}{\rho^f} \, \mathrm{d}V - \int_{\Gamma^{fs}_0} \bm{w} \cdot \bm{\sigma}^f \bm{n} \, \mathrm{d}A  \nonumber \\
    & + \zeta \left\{ \int_{\Gamma^{fs}_0} \bm{w} \cdot \rho^s_0 \partial_t \bm{v} \, \mathrm{d}A 
    + \int_{\Gamma^{fs}_0} \nabla_{\Gamma} \bm{w} : \bm{\sigma}_{\Gamma}^s \, \mathrm{d}A - \int_{\Gamma^{fs}_0} \bm{w} \cdot \bm{b}_0 \, \mathrm{d}A \right\}  = 0.
    \label{eq:weak_CMM_FSI}
\end{alignat}
We enforce the traction balance condition,
\begin{equation}
    \bm{\sigma}^f \bm{n} + \zeta \, \bm{b}_0 = 0.
\end{equation}
where the traction from CSF relates to the body force on the linear membrane.

\subsection{Solution strategy}

We use distinct solution strategies for the injection phase, $0<t\leq 1~\mathrm{min}$, and the post-injection phase, $t>1~\mathrm{min}$. During injection, the CSF flow is solved using the coupled-momentum FSI method, and the transport equation is solved in a staggered manner using the resulting CSF velocity field.

At the end of injection, $t=1~\mathrm{min}$, we project the concentration field from the injection-phase mesh onto the post-injection FSI mesh and use it as the initial condition for the post-injection transport problem. The mismatch between the injection-phase and deformed post-injection configurations introduces a small mass error; the relative error in total drug mass remains below $1\%$.

We advance the FSI simulation until flow and tissue displacement fields satisfy the quasi-periodicity criterion defined in Appendix~\ref{app:tissue_deform_steady_streaming}. We then record the velocity and mesh-motion fields over one cardiac cycle and reuse them to solve the transport equation over the remaining time interval. This strategy avoids repeated FSI solves during the post-injection phase, substantially reduces computational cost, and enables long-time transport simulations.

\subsection{Spatial discretization}

We use Gmsh~\cite{geuzaine2009gmsh} to mesh the computational domains with unstructured tetrahedra. The mesh is conformal at the interface between the fluid and solid domains. We construct the function spaces over the tetrahedral mesh using linear Lagrange polynomials. The mesh has approximately 7.7 M and 1.7 M elements in the fluid and solid domains, respectively. We chose this mesh resolution based on a mesh refinement study. We tested coarser and finer mesh with 7.1 M and 17.4 M elements in the combined fluid--solid domain respectively and observed no notable differences in the flow and displacement fields.

We use different spatial discretizations during and after injection. The injection-phase problem uses only the fluid mesh. Because the flow is highly advection-dominated due to the injection jet, we refine the mesh by a factor of 5 downstream of the needle port to resolve the flow and concentration fields during injection.

\subsection{Time integration and implementation}

We used the second-order backward differentiation formula (BDF2) for time integration. During injection, we tested $\Delta t = 0.625$ ms and $0.25$ ms and found no notable differences from the solution obtained with $\Delta t = 1.25$ ms. We therefore used $\Delta t = 1.25$ ms for all injection simulations. For post-injection simulations, we tested $\Delta t = 1.25$ ms and $16.667$ ms and found no notable differences from the solution obtained with $\Delta t = 12.5$ ms. We therefore used $\Delta t = 12.5$ ms post-injection.

The fluid-solid and the mesh motion problems are nonlinear, hence we linearize the form shown in Eq.~\ref{eq:weak_ALE_FSI} using the Newton-Raphson algorithm. We solve the resulting linear systems using GMRES with an algebraic multigrid preconditioner. We implemented all simulations in the open-source finite element package FEniCS~\cite{logg2012automated,alnaes2015fenics}.

\section{Calibration of ALE-FSI model parameters}
\label{app:ale-fsi_param}

For the ALE-FSI simulations, we calibrate the effective Young's modulus, $E$, of the combined tissue against the in vivo pulse-wave speed.
We use pulse-wave speed as the calibration target because it is sensitive to tissue stiffness.
We estimate an initial value of $E$ for the combined tissue of dura mater and epidural fat using the Voigt rule of mixtures for hoop stiffness.
Because the dura mater is thin, we do not resolve it as a separate layer in the solid domain, $\Omega_s$, and take $h_{\mathrm{combined}}=4$~mm as the thickness of $\Omega_s$.
Considering the Young's modulus of dura mater as $4~\mathrm{MPa}$~\cite{runza1999lumbar,cavelier2022tensile} with thickness $0.2~\mathrm{mm}$~\cite{cavelier2022tensile}, and epidural fat as $10~\mathrm{kPa}$~\cite{shoham2016biomechanics} with thickness $4~\mathrm{mm}$, the effective modulus is
\begin{equation}
E
=
\frac{
E_{\mathrm{dura}}h_{\mathrm{dura}}
+
E_{\mathrm{fat}}h_{\mathrm{fat}}
}{
h_{\mathrm{combined}}
}
=
\frac{
(4.0~\mathrm{MPa})(0.2~\mathrm{mm})
+
(0.01~\mathrm{MPa})(4~\mathrm{mm})
}{
4~\mathrm{mm}
}
=
210~\mathrm{kPa}.
\label{eq:voigt_rule_of_mixtures}
\end{equation}
However, the simulation with $E=200~\mathrm{kPa}$ predicts a pulse-wave speed of $4.28~\mathrm{m/s}$, which is higher than that reported in vivo ($1.938~\mathrm{m/s}$)~\cite{sass_3d_2017}.
This overestimate is expected for two reasons.
First, we model the spinal cord and nerve roots as rigid, which removes their contribution to the compliance of the subarachnoid space.
Second, the Voigt rule of mixtures assumes uniform strain across the constituent materials and therefore generally provides an upper-bound estimate of the effective stiffness.
We therefore tested lower Young's moduli of $E=175$, $150$, $125$, $100$, and $75~\mathrm{kPa}$, while holding all other model parameters fixed. 
We track the arrival of the systolic flow-rate peak over $0$--$40~\mathrm{cm}$, which approximately spans the in vivo measurement locations, and calculate the pulse-wave speed using a linear fit of peak-arrival time against axial distance.

\begin{figure}[!tbp]
    \centering
    \includegraphics[width=0.5\linewidth]{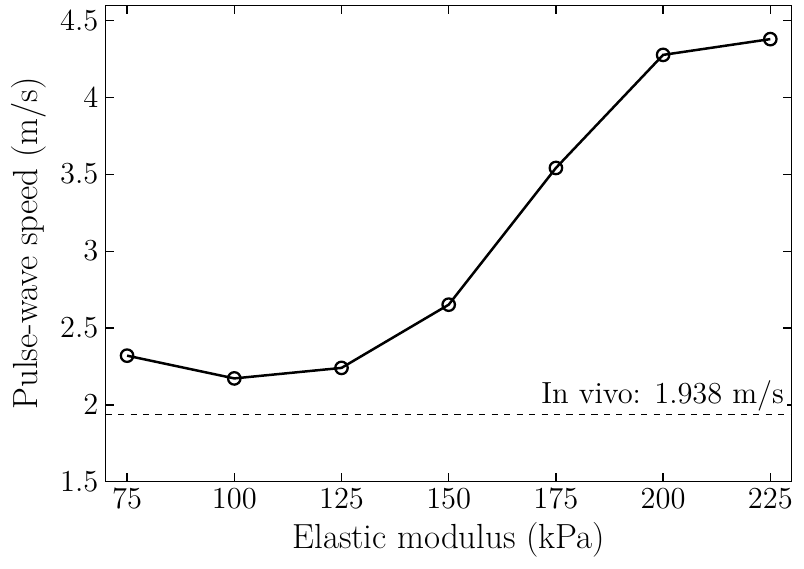}
    \caption{Pulse-wave speed predicted by the ALE-FSI model for different effective Young's moduli. The model predicts pulse-wave speeds of $2.321$, $2.173$, $2.241$, $2.652$, $3.542$, $4.277$, and $4.380~\mathrm{m/s}$ for $E=75$, $100$, $125$, $150$, $175$, $200$, and $225~\mathrm{kPa}$, respectively. The dashed line denotes the in vivo value of $1.938~\mathrm{m/s}$ reported in~\cite{sass_3d_2017}.}
    \label{fig:ale_pws_calibration}
\end{figure}

Figure~\ref{fig:ale_pws_calibration} plots the pulse wave speed versus $E$. The simulation with $E=100~\mathrm{kPa}$ predicts a pulse-wave speed of $2.173~\mathrm{m/s}$, the closest to the in vivo value among the tested cases. We therefore use $E=100~\mathrm{kPa}$ for our baseline ALE--FSI simulations.

\section{Calibration of CMM-FSI model parameters}
\label{app:cmm-fsi_param}
For the CMM-FSI simulations, we calibrate the linear membrane stiffness, $E_\Gamma=E\zeta$, against the in vivo pulse-wave speed, following the procedure of Appendix~\ref{app:ale-fsi_param}.
We report $E_\Gamma$ in terms of the equivalent Young's modulus $E = E_\Gamma/\zeta$ of the tissue with thickness $\zeta = 4~\mathrm{mm}$.
Applying the Voigt rule of mixtures (Eq.~\ref{eq:voigt_rule_of_mixtures}) to the membrane gives the stiffness as $E_\Gamma = E_{\mathrm{dura}}h_{\mathrm{dura}} + E_{\mathrm{fat}}h_{\mathrm{fat}} = 840~\mathrm{N/m}$, which corresponds to $E = 210~\mathrm{kPa}$ for the $4~\mathrm{mm}$ layer. 
However, the simulation with $E=200~\mathrm{kPa}$, close to this estimate, predicts a pulse-wave speed of $6.949~\mathrm{m/s}$, which is higher than the in vivo value of $1.938~\mathrm{m/s}$~\cite{sass_3d_2017}. 
We therefore tested lower effective moduli of $E=100$, $50$, and $25~\mathrm{kPa}$. 
The four tested values correspond to $E_{\Gamma}=800$, $400$, $200$, and $100~\mathrm{N/m}$, respectively. 
\begin{figure}[!tbp]
    \centering
    \includegraphics[width=0.5\linewidth]{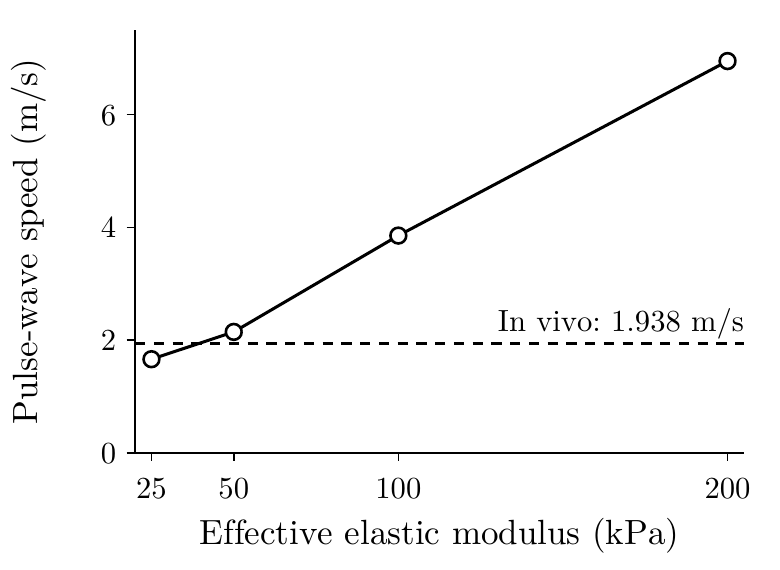}
    \caption{Pulse-wave speed predicted by the CMM-FSI model for different effective Young's moduli, reported for an equivalent $4~\mathrm{mm}$ tissue layer. The model predicts pulse-wave speeds of $1.663$, $2.147$, $3.855$, and $6.949~\mathrm{m/s}$ for $E=25$, $50$, $100$, and $200~\mathrm{kPa}$, respectively. The dashed line denotes the in vivo value of $1.938~\mathrm{m/s}$ reported in~\cite{sass_3d_2017}.}
    \label{fig:cmm_pws_calibration}
\end{figure}
Figure~\ref{fig:cmm_pws_calibration} shows that $E=50~\mathrm{kPa}$ predicts a pulse-wave speed of $2.147~\mathrm{m/s}$, the closest to the in vivo value among the tested cases. Hence, we use $E=50~\mathrm{kPa}$ in the CMM-FSI injection simulations.

\section{CMM-FSI approximation of transport during injection}
\label{app:cmm-fsi_vs_ale-fsi}

We compare the drug transport predictions of CMM-FSI and ALE-FSI for T3 and L3 injections. Because ALE-FSI is computationally expensive, we compare the methods over $30~\mathrm{s}$ of injection.

\begin{figure}
    \centering
    \includegraphics[width=\linewidth]{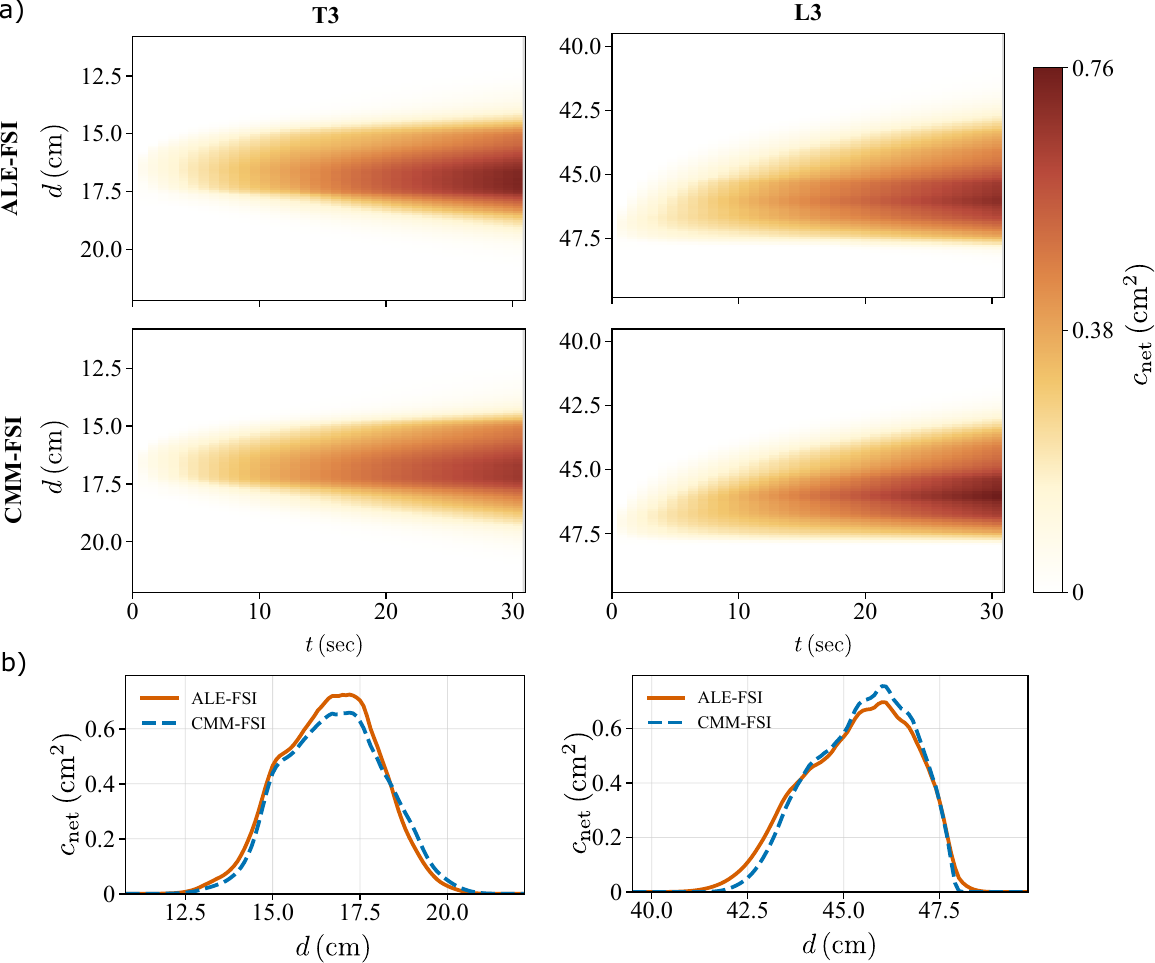}
    \caption{
    Comparison of transport predictions from the ALE-FSI and CMM-FSI models during T3 and L3 injections.
    (a) Spatiotemporal evolution of the cross-sectional net concentration, $c_{\mathrm{net}}$, during $30~\mathrm{s}$ of injection.
    (b) Axial $c_{\mathrm{net}}$ profiles at $t=30~\mathrm{s}$.
    Solid orange curves denote ALE-FSI predictions, and dashed blue curves denote CMM-FSI predictions.
    }
    \label{fig:cmm_vs_ale}
\end{figure}

Fig.~\ref{fig:cmm_vs_ale}a compares the spatiotemporal evolution of $c_{\mathrm{net}}$ predicted by the ALE-FSI and CMM-FSI methods. Both methods show similar axial progression of the drug plume. At $t=30~\mathrm{s}$, the plume locations and overall profile shapes also agree closely, with local differences near the peaks and plume margins; see Fig.~\ref{fig:cmm_vs_ale}b.

We quantify these differences using the relative $L^p$ error of the axial profiles,
\begin{equation}
    \varepsilon_p
    =
    \frac{
        \left\|
        c_{\mathrm{net}}^{\mathrm{CMM}}
        -
        c_{\mathrm{net}}^{\mathrm{ALE}}
        \right\|_{L^p}
    }{
        \left\|
        c_{\mathrm{net}}^{\mathrm{ALE}}
        \right\|_{L^p}
    }
    \times 100,
    \qquad p=1,2.
\end{equation}

For the T3 injection, the relative $L^2$ and $L^1$ errors are $10\%$ and $11.4\%$, respectively. For the L3 injection, the corresponding errors are $9\%$ and $9.5\%$. Because CMM-FSI approximates the ALE-FSI concentration profiles with relative errors of approximately $10\%$ at both injection locations, we use it for the injection-phase simulations reported in this study.

\section{Predictions of CSF flow, tissue deformations and steady streaming}
\label{app:tissue_deform_steady_streaming}

In this section, we present our results of CSF flow, tissue deformations and steady streaming predicted in our FSI and rigid-wall simulations. 
We initialize the velocity, pressure, and displacement fields to zero and advance the simulations until they reach a quasi-periodic state.
Here we choose the criterion for quasi-periodicity as the global relative $L^2$-norm differences between consecutive cardiac cycles to satisfy
\begin{equation}
    \frac{\left\|\phi(\bm{x},t+T_c)-\phi(\bm{x},t)\right\|_{L^2}}{\left\|\phi(\bm{x},t+T_c)\right\|_{L^2}}
    \le 10^{-3},
    \qquad
    \text{where}\, \phi\, \text{represents} \, \bm{v},\, p,\, \text{ or }\bm{u}.
\end{equation}
This tolerance is sufficient to ensure that the cycle-averaged flow rate satisfies
$\bar{Q}(d)\approx 0$ throughout the spinal canal.

To quantify the CSF flow dynamics, we compute the flow rate across cross-section slice $\Gamma_d$ at a distance $d$ from foramen magnum, defined as
\begin{equation}
    Q_d(t) = \int_{\Gamma_d} v_z \mathrm{d}a,
\end{equation}
where $v_z$ is the $z$-component of the CSF velocity. We quantify the tissue deformation by computing relative change in area of cross-section, defined as
\begin{equation}
    \%\Delta A (d,t) = \frac{\int_{\Gamma_d(t)} \mathrm{d}a - \int_{\Gamma_d(0)} \mathrm{d}A}{\int_{\Gamma_d(0)} \mathrm{d}A} \times 100.
\end{equation}

\begin{figure}[!tbp]
    \centering
    \includegraphics[width=\linewidth]{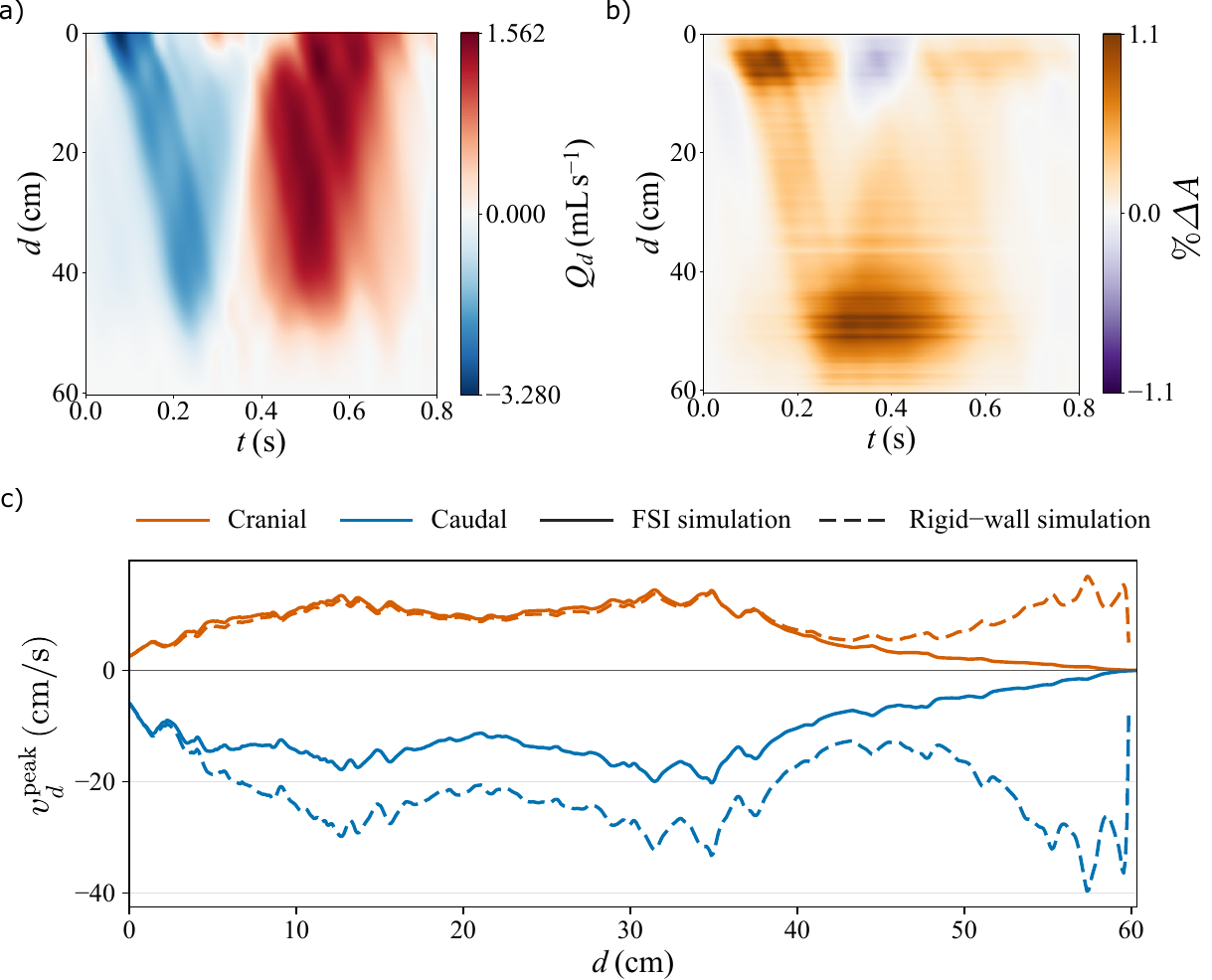}
    \caption{a) Spatiotemporal heatmap plot of flow rate in FSI simulation. b) Cross-sectional area change $\%\Delta A$ with respect to space and time. c) Peak velocities, $v^{\mathrm{peak}}_d$ with respect to distance from foramen magnum. Solid lines correspond to predictions from FSI simulation, and dashed line corresponds to that of rigid-wall simulation.}
    \label{fig:flow_def_appendix}
\end{figure}

In the rigid-wall simulations, the flow rate waveforms $Q_d(t)$ at all locations are identical to the prescribed $Q_{\mathrm{MRI}}$, satisfying the mass conservation. 
However, in the FSI simulation, the flow rate waveform, $Q_d$ varies in phase across locations, and also decays craniocaudally (Fig.~\ref{fig:flow_def_appendix}a). 
In the FSI simulation, the cross-sectional area changes across the spinal canal accommodate the oscillatory CSF volume displacement, allowing $Q_d(t)$ to vary along the closed spinal canal (Fig.~\ref{fig:flow_def_appendix}b).
To quantify the craniocaudal attenuation of oscillatory flow, we define the peak cranial and caudal velocities, $v^{\mathrm{peak}}_d$, at each axial location as the maximum and minimum, respectively, of the cross-section-averaged axial velocity over one cardiac cycle. 
Figure~\ref{fig:flow_def_appendix}c shows that the magnitudes of $v^{\mathrm{peak}}_d$ decrease with increasing distance from foramen magnum in the FSI simulation, whereas the rigid-wall simulation predicts larger values of $v^{\mathrm{peak}}_d$ in the lower levels of spine such as lumbar and sacral.

Next, we compute the cycle-averaged flow (steady streaming) in our simulations. Steady streaming can be defined in two descriptions, Eulerian and Lagrangian. 
However the precise definition of steady streaming in moving domains is unknown. 
We compute the Eulerian steady streaming, also referred to as cycle-averaged velocity by averaging the fluid velocity associated with each ALE mesh node over one cardiac cycle and assign the resulting mean velocity to that node,
\begin{equation}
    \langle\bm{v}\rangle_{\mathrm{E}} = \frac{1}{T_c} \int_t^{t+T_c} \bm{v}\,\mathrm{d} t.
\end{equation}

The Lagrangian steady streaming is particularly relevant to long-time solute transport~\cite{lawrence2019dispersion,parras2025reduced}. We compute the Lagrangian steady-streaming velocity by initializing particles at the mesh nodes and advecting them over one cardiac cycle. 
The Lagrangian steady-streaming velocity is defined as
\begin{equation}
    \langle \bm{v}\rangle_{\mathrm{L}} = \frac{\bm{x}_p(t+T_c) - \bm{x}_p(t)}{T_c},
\end{equation}
where $\bm{x}_p(t)$ denotes the particle position at time $t$. Because the computed particle displacement can depend on the starting phase within the cardiac cycle, we evaluate $\langle\bm{v}\rangle_{\mathrm{L}}$ for 16 uniformly distributed starting times over one cycle and average the resulting velocities.

\begin{figure}[!tbp]
    \centering
    \includegraphics[width=\linewidth]{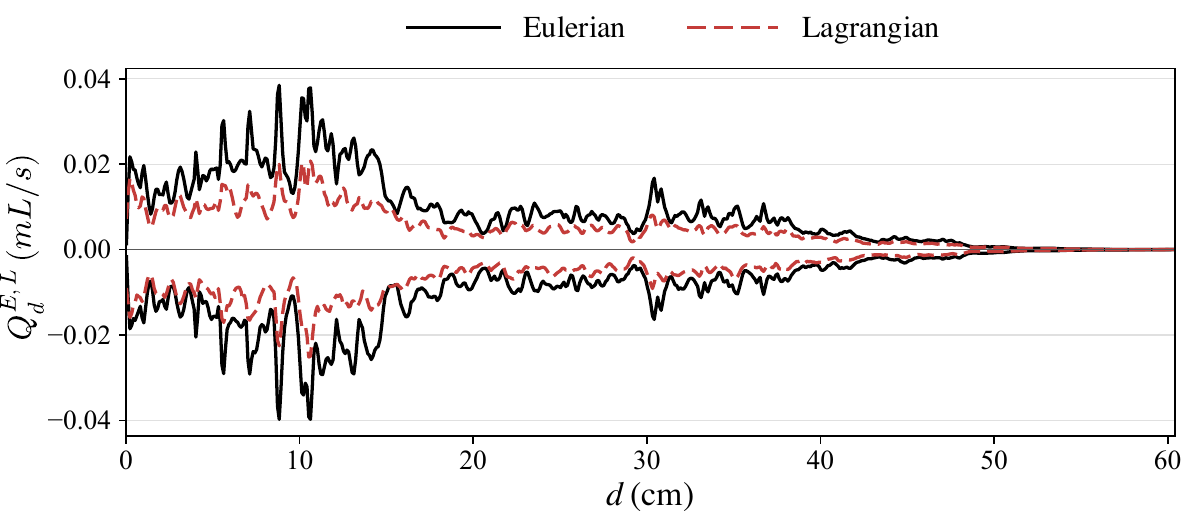}
    \caption{Cranial and caudal components of Eulerian and Lagrangian steady-streaming flow rate along the spinal canal in the FSI simulation. Positive and negative values denote cranially and caudally directed flow, respectively. The Lagrangian steady streaming is smaller in magnitude than the Eulerian streaming, while both profiles show similar axial variation and approach zero toward the caudal end.}
    \label{fig:strength_ss_appendix}
\end{figure}

To quantify the axial variation of steady streaming, we compute the flow rate due to the steady streaming at slice $\Gamma_d$, 
\begin{equation}
    Q^{\mathrm{E,L}}_{d,\mathrm{cra}} = \int_{\Gamma^f_d} \max (0,\langle v_z \rangle_{\mathrm{E,L}})\,\mathrm{d}a \qquad Q^{\mathrm{E,L}}_{d,\mathrm{cau}} = \int_{\Gamma^f_d} \min (0,\langle v_z \rangle_{\mathrm{E,L}})\,\mathrm{d}a
\end{equation}

Fig.~\ref{fig:strength_ss_appendix} plots the strength of steady streaming using the Eulerian and Lagrangian descriptions of steady streaming.
Although the Lagrangian steady-streaming velocity is more directly related to long-time solute transport, its evaluation near the cranial and caudal boundaries is sensitive to particle trajectories leaving the computational domain.
This is particularly relevant when comparing the FSI and rigid-wall models because they use different caudal boundary conditions.
We therefore use the Eulerian steady-streaming flow rate for comparisons between the two models.
In the FSI simulation, the Eulerian and Lagrangian descriptions show similar axial variation, although the Lagrangian magnitude is relatively smaller.

\end{appendices}

\newpage
\bibliography{sn-bibliography}

\end{document}